\documentclass[aps,prl,reprint,amsmath,amssymb,nofootinbib]{revtex4-2}
\usepackage[T1]{fontenc}
\usepackage{lmodern,graphicx,microtype}
\usepackage[hidelinks]{hyperref}
\newcommand{\AuthorName}{Myunglae Jo}
\newcommand{\AuthorDepartment}{Department of Physics, Kyungpook National University}
\newcommand{\AuthorCity}{Daegu, 41566, Republic of Korea}
\newcommand{\AuthorMail}{\href{mailto:myunglae.jo@knu.ac.kr}{myunglae.jo@knu.ac.kr}}

\hypersetup{pdfauthor={Myunglae Jo}}
\newcommand{\papertitle}{Charge Fluctuations and the Kohn--Sham Gap in a Breaking Bond}
\newcommand{\ks}{\kappa_s}
\newcommand{\tc}{T_c}
\newcommand{\Htwo}{\mathrm{H}_2}

\newcommand{\EE}{\mathbb E}
\newcommand{\V}{\operatorname{Var}}
\newcommand{\E}{\mathcal Q}

\newcommand{\lead}[1]{\par\textit{#1.}---}

\newcommand{\av}[1]{\langle #1\rangle}
\begin{document}
\title{\papertitle}
\author{\AuthorName}
\thanks{Contact author: \AuthorMail}
\affiliation{\AuthorDepartment, \AuthorCity}
\begin{abstract}
The Kohn--Sham determinant of stretched $\mathrm{H}_2$ has the exact density but puts both electrons on one atom half the time. We prove a sharp lower bound on the kinetic correlation energy needed to suppress such charge fluctuations in a two-electron singlet. One electron's state must change sides as the other crosses the bond, and the Kohn--Sham gap sets the least cost. The bound rises to $\pi^2/8$ gaps as charge localizes; a symmetric Hubbard dimer costs at most one. As $\mathrm{H}_2$ dissociates the cost-to-gap ratio diverges: the gap is exponentially small, but dipole correlation costs at least $c/R^6$ at bond length $R$.
\end{abstract}
\maketitle
A breaking bond is a basic test of how density functional theory describes strong correlation \cite{baer,fuchs,hel}. For $\Htwo$ the exact spin-restricted Kohn--Sham (KS) determinant has the same density as the interacting ground state \cite{ks}, and both place one electron on average on each side of the bond. Their charge fluctuations differ. In the determinant the two electrons occupy the same orbital independently, so the probability of finding both on the same side is $1/2$ at every bond length. In the molecule the repulsion between the electrons suppresses double occupation, and this probability tends to zero as the bond breaks. Suppressing the fluctuations at fixed density costs kinetic energy, which appears as the kinetic correlation energy $\tc$, the kinetic energy of the interacting state minus that of the determinant \cite{lp,ug,t09,t10}. How large must this cost be, and which energy sets its scale?

Two features of the exact KS system point to an answer. As the bond stretches, the KS potential develops a barrier between the nuclei \cite{bbs,gb,hel}, part of which reflects the change in the state of one electron as the other crosses the bond \cite{bbs,gb,hunter,p6,kks}. At the same time the bonding and antibonding levels approach degeneracy and the KS gap narrows \cite{gvg,tmm}. In the symmetric Hubbard dimer, the simplest lattice model of a bond \cite{car,GP}, the gap fixes the cost. For a repulsive interaction and the same hopping in the interacting and KS systems, the kinetic correlation energy is a fraction of the KS gap set only by how often both electrons occupy the same site, and it rises to one full gap as the charge localizes [Eq.~(\ref{eq:chord})]. The question is whether the gap also controls the cost for electrons that move in continuous space.

In this Letter we prove that the KS gap $\ks$ sets a minimum for this cost in every two-electron singlet with a continuous positive density and a local KS reference. Consider a region that contains one electron on average, and let $D$ be the variance of the electron number in it. Then $\tc$ is at least $\ks$ times a function of $D$ that vanishes at the determinant's value $D=1/2$ and rises to $\pi^2/8$ as the charge localizes completely ($D\to0$). The bound is sharp. At every fixed $D$ strictly between zero and one there are two-electron states for which the ratio $\tc/\ks$ comes arbitrarily close to this function.

The bound follows from the conditional state of one electron given the position of the other. In the determinant this state is the same wherever the other electron is, and $\tc=0$. Repulsion suppresses double occupation, so the conditional state lies mostly in the half of space opposite the other electron. It must therefore turn from one half to the other as that electron crosses the bond. The turn is one part of $\tc$, which is the density-weighted gradient energy of the conditional state as the position of the other electron varies. The first KS excitation multiplies the occupied orbital by a function that changes across the bond, and its energy is a gradient energy weighted by the same density. The gradient energy of any function of position, divided by the variance of the function, is at least the gap. The number variance fixes the least amount by which the conditional state must turn. Let an angle measure the weight of this state in the two halves. In the limit of complete localization the angle is $0$ on one side of the bond and $\pi/2$ on the other, and its variance is $(\pi/4)^2$. Each of the two electrons contributes at least $\ks$ times this variance, so that $\tc\ge2\ks(\pi/4)^2=(\pi^2/8)\ks$.

\begin{figure*}[t]
\includegraphics[width=\textwidth]{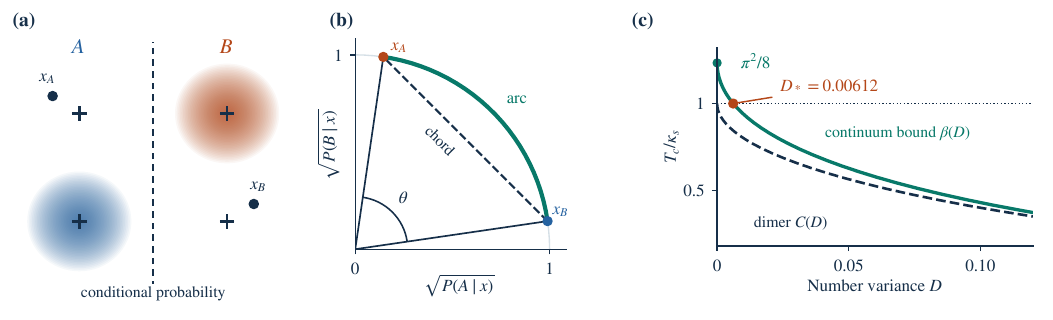}
\caption{How the electron number in one half of space constrains the conditional state. (a) The dot locates the first electron on side $A$ (top) or $B$ (bottom) of the same bond. Shading indicates the distribution of its partner. (b) The square roots of the two conditional probabilities trace an arc of the unit circle as the first electron crosses the bond. The endpoints, separated by the angle $\theta$, have interchanged probabilities in this example. (c) At matched number variance $D$, the continuum bound $\beta$ (solid) and the symmetric dimer result $C$ (dashed) are half the squared arc and chord lengths, respectively. Below $D_*$ the bound exceeds one KS gap.}
\label{fig:one}
\end{figure*}

This angle places the conditional state on the unit circle. In the dimer a hop joins the two end states directly, at a cost set by the squared length of the chord between them. In continuous space the normalized conditional state passes through all intermediate angles, and the longer arc takes the place of the chord (Fig.~\ref{fig:one}). At the same $D<1/2$ the minimum therefore exceeds the cost in the dimer.

In $\Htwo$ this minimum is only part of the cost. We prove that $\tc/\ks$ diverges as the internuclear distance $R$ grows, because $\ks$ has an exponentially decaying upper bound while $\tc\ge c/R^6$ with $c>0$. The number variance registers on which side of the bond the electrons are, but not how they move within the atoms. There, where the density is high, repulsion also correlates the dipoles of the two atoms. Their coupling is of order $R^{-3}$, and $\tc$ is at least of the order of its square. In our configuration-interaction calculations the ratio of $\tc$ to a variational upper bound on $\ks$ passes one near $5.43$ bohr and exceeds five at $20$ bohr in each of the three bases tested. For a Heitler--London pair of rigid atomic orbitals, which localizes the charge but has no dipolar response, the ratio stays within $0.06\%$ of $\pi^2/8$ from $12$ to $20$ bohr.

\lead{Main result}
In atomic units, let $\Psi(x,y)$ be the normalized real spatial wave function of a two-electron singlet with finite kinetic energy, continuous positive density $n$, and a local spin-restricted KS reference in the sense of Eq.~(\ref{eq:gap}) below. We write $\tc=T-T_s[n]$ and let $\ks$ be the gap from the occupied spatial orbital to the next level, including a possible continuum threshold. Divide space into two regions $A,B$ containing one electron each on average (a balanced partition), and let $N_A$ be the electron number in $A$. Then $D=\V N_A$ is also the probability of finding both electrons in the same region. We find
\begin{equation}
 \tc\ge\ks\,\beta(D),\qquad
 \beta(D)=\tfrac12[\arcsin(1-2D)]^2 .
 \label{eq:main}
\end{equation}
The KS determinant has $D=1/2$ and $\beta=0$. As fluctuations are suppressed, the minimum cost in gap units rises to $\pi^2/8$. The coefficient is optimal for each $0<D<1$ in the stated class (Appendix D). For a positive gap,
\begin{equation}
 D<D_*=\tfrac12(1-\sin\sqrt2)
 \quad\Longrightarrow\quad \ks<\tc .
 \label{eq:test}
\end{equation}
A variance below $D_*\simeq0.00612$ thus suffices for $\tc$ to exceed one KS gap, a value that the symmetric dimer never exceeds. For $\beta(D)>0$, Eq.~(\ref{eq:main}) can also be read as an upper bound on the gap in terms of two properties of the interacting state, $\ks\le\tc/\beta(D)$. For a singlet ground state, Appendix B adds a lower bound on $\ks$, the smaller of the excitation thresholds in the symmetric and antisymmetric spatial sectors. References~\cite{Savin,BA} compare KS gaps with excitation energies.

\lead{Kinetic energy and the KS gap}
To derive Eq.~(\ref{eq:main}) we write the gap and the kinetic correlation energy as gradient energies with the same weight. Let $p=n/2$ and $g=\sqrt p$. Since the occupied KS orbital $g$ is positive, we can write any trial orbital as $gf$ with a multiplier $f$. Its component orthogonal to $g$ has squared norm $\V_p f=\int pf^2\,dx-(\int pf\,dx)^2$. The KS equation for $g$ reduces the quadratic form relative to the occupied level to $\tfrac12\int p|\nabla f|^2\,dx$. The variational principle then gives the weighted Poincar\'e inequality in gap form \cite{Feyn,poin,sm},
\begin{equation}
 \ks=\inf_{\V_p f>0}Q_f,\qquad
 Q_f=\frac{\int p|\nabla f|^2\,dx}{2\V_p f}.
 \label{eq:gap}
\end{equation}
We take the local KS operator defined by this closed form, with real multipliers of finite weighted norm and gradient norm (Sec.~S1 of Ref.~\cite{sm}).

Given the first electron at $x$, its partner occupies the normalized conditional state $u(x)=\Psi(x,\cdot)/g(x)$ in $L^2(dy)$. In $\nabla_x\Psi=u\nabla g+g\nabla_xu$ the cross term vanishes upon integration over $y$ because $\langle u,\nabla_xu\rangle_y=0$. Summed over both electrons, the first term gives $T_s[n]=\int|\nabla g|^2dx$. The second gives \cite{bbs,gb}
\begin{equation}
 \tc=\int p(x)\|\nabla_xu(x)\|_y^2\,dx .
 \label{eq:conditional}
\end{equation}
Thus Eq.~(\ref{eq:main}) constrains the integral of the kinetic potential $v_{\rm kin}(x)=\|\nabla_xu(x)\|_y^2/2$ against $n$. To apply Eq.~(\ref{eq:gap}) to this integral we need a scalar measure of how $u$ changes across the bond.

\lead{From the number variance to an angle}
The electron number in one fragment probes how the two electrons share the bond \cite{frad,aim}. At each $x$, the square roots of the probabilities of finding the partner in $A$ and $B$ specify an angle \cite{Woot},
\begin{equation}
 (\cos\alpha,\sin\alpha)=(\|\mathbf1_Au\|_y,\|\mathbf1_Bu\|_y),
 \quad 0\le\alpha\le\pi/2 .
 \label{eq:alpha}
\end{equation}
The indicators $\mathbf1_A,\mathbf1_B$ act on $y$, so differentiating with respect to $x$ produces no boundary term. For each component the gradient of its norm is bounded in magnitude by the norm of its gradient. The resulting point on the unit circle moves with speed $|\nabla\alpha|$, and Eq.~(\ref{eq:gap}) with $f=\alpha$ gives
\begin{equation}
 \tc\ge\int p|\nabla\alpha|^2\,dx\ge2\ks\V_p\alpha .
 \label{eq:angle}
\end{equation}
A companion study applies a related angular estimate to a constrained search at the Hartree--Fock density \cite{companion}. The derivation here does not rely on it, and the gap and $T_s$ both belong to the density of $\Psi$.

It remains to infer the spread of $\alpha$ from the number variance. Allow $w=\int_Ap$ to take any value in $(0,1)$ and put $v=1-w$. Draw two positions \emph{independently}, one from $p$ conditioned on $A$ and the other from $p$ conditioned on $B$. Write $a,b$ for the sampled angles and $\EE$ for expectation over these draws. The joint probability $q=P(x\in A,y\in B)$ for the actual electrons enters only through the means $\EE\sin^2 a=q/w$ and $\EE\sin^2 b=1-q/v$. Since $\sigma^2=\V N_A=4wv-2q$ and $\sigma_{\rm KS}^2=2wv$, the suppression of number fluctuations relative to the determinant is
\begin{equation}
 1-\frac{\sigma^2}{\sigma_{\rm KS}^2}
 =\EE[\sin(a+b)\sin(a-b)] .
 \label{eq:count}
\end{equation}
Suppressed fluctuations therefore require different angles on the two sides. For $\delta=|a-b|$ the absolute value of the right side of Eq.~(\ref{eq:count}) is at most $\EE\sin\delta\le\sin\EE\delta$. Because we sampled $a$ and $b$ independently, the variance decomposition gives
\begin{align}
 wv(\EE\delta)^2&\le wv\,\EE\delta^2 \nonumber\\
 &=\V_p\alpha-w^2\V a-v^2\V b .
 \label{eq:spread}
\end{align}
Inverting the sine on $[0,\pi/2]$ in Eq.~(\ref{eq:count}) and using Eq.~(\ref{eq:angle}) yields
\begin{equation}
 \tc\ge2\ks wv\,\bigl[\arcsin(1-\sigma^2/\sigma_{\rm KS}^2)\bigr]^2 .
 \label{eq:general}
\end{equation}
For $w=v=1/2$ we recover Eq.~(\ref{eq:main}) with $\sigma^2=D$, whether or not $\Psi$ has a reflection symmetry.

To see why the coefficient is sharp, consider two density lobes joined by a region of vanishingly small density. A nearly optimal multiplier interpolates between two constants. Rotating the conditional state in proportion to this multiplier approaches the bound. Appendix D varies the density at fixed $D$ without imposing a Coulomb ground-state condition.

\lead{Comparison with the Hubbard dimer}
The same quantities can be evaluated exactly on two sites. Take the same hopping $t>0$ in the half-filled symmetric Hubbard dimer and its KS reference. Hopping couples the covalent and even ionic singlets with matrix element $-2t$. Their ground-state amplitudes are $\sqrt{1-D}$ and $\sqrt D$ for repulsive on-site interaction $U$. Thus $T=-4t\sqrt{D(1-D)}$, $T_s=-2t$ and $\ks=2t$ in site-occupation density functional theory \cite{car,GP,sm}. For $\theta=\arcsin(1-2D)$ and $0<D<1/2$,
\begin{align}
 \left.\frac{\tc}{\ks}\right|_{\rm dimer}
 &=C(D)=1-2\sqrt{D(1-D)}\nonumber\\
 &=2\sin^2(\theta/2)<\theta^2/2=\beta(D).
 \label{eq:chord}
\end{align}
On the two sites the conditional vectors have components $\sqrt D$ and $\sqrt{1-D}$ in opposite order. Hopping couples these endpoints directly and measures the chord between them. In the continuum, the kinetic correlation energy bounds the spatial variation of the angle on the unit circle [Eq.~(\ref{eq:angle})], and at fixed $D$ the resulting bound involves the squared arc length.

The gain over the dimer comes from keeping the conditional vector normalized along the way. Applying Eq.~(\ref{eq:gap}) separately to the components of $\mathbf e=(\cos\alpha,\sin\alpha)$ recovers just the chord bound. Indeed, for $\ks>0$ this gives $\tc/\ks\ge2(1-|\langle\mathbf e\rangle_p|^2)$. The probabilities of finding both electrons in $A$ and both in $B$ are $D/2$ each, so Cauchy--Schwarz on each region bounds each mean component by $(\sqrt D+\sqrt{1-D})/2$. Hence $\tc/\ks\ge C(D)$, and $C(D)$ never exceeds one.

\lead{Hydrogen at large separation}
We now ask how much of the kinetic correlation energy of a real bond the number variance accounts for. Excitation calculations show the KS gap narrowing in stretched $\Htwo$ \cite{gvg}, and tunneling between fragments suggests an exponentially small splitting \cite{tmm}. To compare its decay with that of $\tc$, take the nonrelativistic Coulomb ground state and divide space at the perpendicular bisector of the bond. We prove that for every $0<\lambda<1$ and all sufficiently large internuclear distances $R$ in bohr,
\begin{equation}
 0<\ks\le C_\lambda e^{-\lambda R},\qquad
 \tc\ge c R^{-6},
 \label{eq:h2}
\end{equation}
with $C_\lambda,c>0$ independent of $R$, so that $\tc/\ks\to\infty$ as $R\to\infty$. Localization puts one electron on each atom with probability tending to one, i.e., $D\to0$ (Appendix A), so $\beta(D)$ tends to $\pi^2/8$. The minimum $\ks\beta(D)$ required by the number variance is then exponentially small, and at large separation $\tc$ cannot be written as the gap times a bounded function of $D$. Both energies tend to zero. To see this for $\tc$, let $E$ and $e$ be the two- and one-electron ground energies with nuclear repulsion omitted. Since $g$ is an admissible one-electron orbital and the electron repulsion is positive, $\tc\le E-2e$. The right side tends to zero as $E\to-1$ and $e\to-1/2$.

\begin{figure*}[t]
\includegraphics[width=\textwidth]{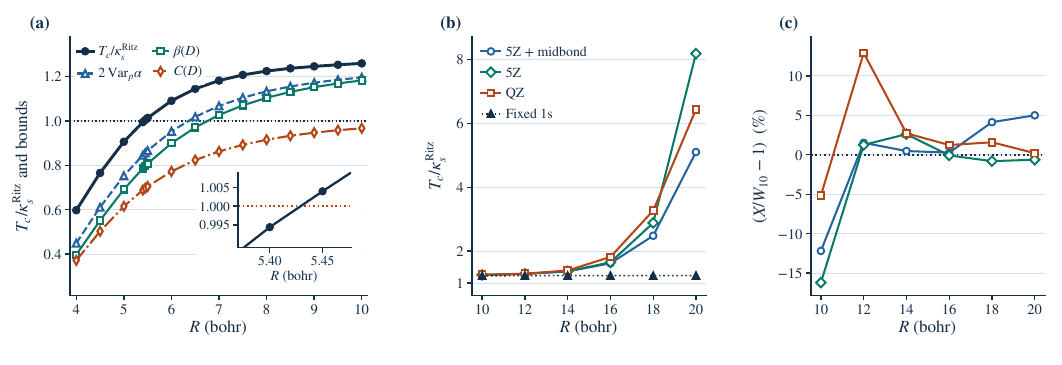}
\caption{Clamped $\Htwo$. (a) Full configuration interaction in aug-cc-pV5Z with midbond functions. The inset enlarges the crossing of $\tc/\kappa_s^{\rm Ritz}$ through unity. The FCI wave function gives the lower bounds $2\V_p\alpha$ and $\beta(D)$ on $\tc/\ks$ at its density and fixes $D$ for the dimer. (b) Basis dependence at large separation. The other bases are aug-cc-pV5Z and aug-cc-pVQZ on the nuclei alone. Triangles denote the fixed-$1s$ Heitler--London pair. (c) Signed deviation $100(X/W_{10}-1)$ of $X=T_c-(\pi^2/8)\kappa_s^{\rm Ritz}$ from the hydrogen dispersion sum through $C_{10}/R^{10}$. Basis symbols as in (b). Lines join calculated points.}
\label{fig:two}
\end{figure*}

The two estimates in Eq.~(\ref{eq:h2}) come from different regions of space. A trial KS multiplier can change sign in the dilute midplane at exponentially small cost. The estimate for $\tc$ comes from the neighborhood of the nuclei, where the density stays bounded away from zero. There Eq.~(\ref{eq:conditional}) forces $\Psi$ to be close to a product if $\tc$ is small, but the Coulomb repulsion couples the motion of the two electrons about opposite nuclei. We test the Schr\"odinger equation with a product $FG$ of transverse dipoles of unit moment, one on each atom. For the exact state $\langle\Psi,(H-E)FG\rangle=0$, where $H$ is the two-electron Hamiltonian. For the product approximation the one-body terms vanish by parity, and the repulsion leaves the dipole coupling $R^{-3}+O(R^{-4})$. The two matrix elements differ by at most a constant times $\sqrt{\tc}$, which must therefore be at least of order $R^{-3}$. Squaring gives the $R^{-6}$ lower bound, with no input from a dispersion coefficient (Appendix C).

\lead{Numerical results for $\Htwo$}
To see how much of $\tc$ the bound accounts for at finite separation, we evaluated $\tc$ from full configuration-interaction (FCI) wave functions using Eq.~(\ref{eq:conditional}). For each FCI density we minimized Eq.~(\ref{eq:gap}) over a finite span of axially symmetric trial functions odd under midplane reflection (Sec.~S3 of Ref.~\cite{sm}). With exact integration this Ritz value $\kappa_s^{\rm Ritz}$ is an upper bound on the gap at that density. Changing the orbital basis changes the density itself \cite{inv2,p2}.

In four orbital bases with midbond functions $\tc/\kappa_s^{\rm Ritz}$ rises from about $0.994$ at $5.40$ bohr to $1.004$ at $5.45$ bohr, crossing unity near $5.43$ bohr by linear interpolation [Fig.~\ref{fig:two}(a) and Table S1 of Ref.~\cite{sm}]. Since the exactly integrated Ritz value can only overestimate the gap, and the numerical error is far below the margin of $0.4\%$ (Sec.~S4 of Ref.~\cite{sm}), the ratio at $5.45$ bohr shows $\tc>\ks$ for the computed densities, whereas the value at $5.40$ bohr leaves the ordering open. At $5.45$ bohr the number variance is still $0.0236$ in the basis of Fig.~\ref{fig:two}(a), nearly four times $D_*$, and the corresponding bound is only $0.797$. Among the sampled separations, $2\V_p\alpha$ first exceeds unity at $6.5$ bohr and $\beta(D)$ at $7$ bohr. By Eq.~(\ref{eq:angle}), $\tc>\ks$ then holds without computing the gap. At $7$ bohr the computed ratio is $1.18$ and $\beta(D)=1.03$, while the dimer at the same $D$ reaches only $0.86$. In the same basis, with the Ritz value in place of the gap, which can only raise the share, the bound $\ks\beta(D)$ accounts for $66\%$ of $\tc$ at $4$ bohr, $87\%$ at $7$ bohr and $94\%$ at $10$ bohr (Table S2 of Ref.~\cite{sm}).

At larger distances $\beta\le\pi^2/8$ limits this share, in the same basis, to about $96\%$ at $12$ bohr and $24\%$ at $20$ bohr. The fixed-$1s$ Heitler--London pair, which localizes the charge without deforming the atoms, shows what the number variance misses. Its ratio stays within $0.06\%$ of $\pi^2/8$ from $12$ to $20$ bohr, while the FCI ratio grows well beyond this value [Fig.~\ref{fig:two}(b) and Table S7 of Ref.~\cite{sm}]. At $20$ bohr it reaches $5.10$ in aug-cc-pV5Z with midbond functions, $8.18$ without them and $6.44$ in aug-cc-pVQZ. This spread arises mainly in the gap, because Gaussian orbitals misrepresent the exponential density tail near the midplane (Sec.~S7 of Ref.~\cite{sm}). The quadrature, tested in the first of these bases, has a much smaller effect (Sec.~S5 of Ref.~\cite{sm}).

We compare the remaining cost with the dispersion energy. At fixed density a negative term in the correlation energy that is quadratic in interaction strength contributes an equal positive amount to the kinetic correlation energy \cite{Strom}. A related variational analysis with fixed monomer densities balances a quadratic kinetic cost against a linear coupling between the fragments \cite{Kooi}. This motivates comparing $X=\tc-(\pi^2/8)\kappa_s^{\rm Ritz}$, the excess of $\tc$ over the $D\to0$ bound evaluated with the Ritz value, with the hydrogen dispersion sum $W_{10}=\sum_{j=3}^5 C_{2j}/R^{2j}$ \cite{Yan,MB}. From $14$ to $20$ bohr the two agree to about $5\%$ in all three bases [Fig.~\ref{fig:two}(c)], so there the excess has the size of the dispersion energy. At shorter distances $X$ is sensitive to the coefficient of the subtracted term. The sign of $X-W_{10}$ depends on the basis, so the comparison supports a common scale but neither a prefactor for $\tc$ nor an additive decomposition of it (Sec.~S7 of Ref.~\cite{sm}).

\lead{Conclusion}
We have shown that suppressing charge fluctuations in a two-electron singlet costs a minimum kinetic correlation energy set by the KS gap, with a coefficient that is optimal at each number variance. The minimum arises because the conditional state of one electron must turn as the other crosses the bond. At the same number variance it exceeds, in gap units, the value in the symmetric dimer because in continuous space the turn passes through every intermediate angle. In stretched $\Htwo$, the number variance tells us how rarely both electrons occupy the same side of the bond, and from $4$ to $10$ bohr the minimum it sets is most of the computed $\tc$. Even when they remain on opposite sides, their dipolar motion is correlated at a kinetic cost that ultimately far exceeds the gap. At large separation $\tc$ is therefore not the gap times a bounded function of the number variance. The lower bound in Eq.~(\ref{eq:h2}) points to the correlated motion within the atoms as the missing ingredient.

For $N$ particles the angular estimate in Eq.~(\ref{eq:angle}) applies with $p=n/N$, an overall factor $N/2$ and the infimum in Eq.~(\ref{eq:gap}), which is then in general not a KS gap. The estimate limits $T-T_W[n]$ from below, where $T_W[n]=\tfrac12\int|\nabla\sqrt n|^2dx$ \cite{HHO,LPS} (Sec.~S6 of Ref.~\cite{sm}). With several occupied orbitals this difference includes $T_s-T_W$ as well as $\tc$, whereas for a two-electron singlet the bound isolates $\tc$ itself. It remains open how to bound $\tc$ alone for several occupied orbitals, and which fluctuation registers the dipolar cost.
\begin{acknowledgments}
M.J. acknowledges support from an Institute of Information \& Communications Technology Planning \& Evaluation (IITP) grant funded by the Korean government (IITP-2026-RS-2024-00437191), from National Research Foundation of Korea (NRF) grants funded by the Korean government (RS-2018-NR031074 and RS-2023-00256050), from the Ministry of Education (MOE) through the Glocal 30 program of Kyungpook National University, and from the MOE and Daegu Metropolitan City through the ANCHOR program of the Daegu ANCHOR Center (2026-ANCHOR-03-001).
\end{acknowledgments}

\lead{Data availability}
The wave functions, tabulated results, and code for the calculations in the Supplemental Material are openly available \cite{data}.

\lead{Conflicts of interest}
The author has no conflicts of interest.

\lead{AI Use Disclosure}
During the preparation of this work, the author used Claude (Anthropic) and ChatGPT (OpenAI) to assist with theoretical and numerical analyses, computer programming, and the drafting and editing of the manuscript. The author designed the study, made the analysis decisions, interpreted the results, reviewed and edited the content as needed, and takes full responsibility for the article. No generative image model was used.

\clearpage
\appendix
\noindent\textbf{End Matter}\par
\setcounter{equation}{0}
\renewcommand{\theHequation}{appA.\arabic{equation}}\renewcommand{\theequation}{A\arabic{equation}}
\lead{Appendix A. Separation of the two electrons}
For protons $\mathbf R_\pm=\pm R\hat z/2$ put $r_\pm(x)=|x-\mathbf R_\pm|$,
$h=-\Delta/2-r_+^{-1}-r_-^{-1}$, $H=h_x+h_y+W$, and $W=|x-y|^{-1}$. We write $e=\inf\sigma(h)$ and $E=\inf\sigma(H)$. No nuclear repulsion is included. The symbol $q_h$ denotes the quadratic form of $h$.

Let $R\ge64$, $L=\sqrt R$ in atomic units. Let $\omega(r)$ vanish for $r\le L$, increase linearly to $\pi/2$ over $[L,2L]$ and remain constant thereafter. Put $\chi_\pm=\cos\omega(r_\pm)$ and $\chi_0=(1-\chi_+^2-\chi_-^2)^{1/2}$. The two near supports, the balls $r_\pm\le2L$, are disjoint. The Ismagilov--Morgan--Simon localization identity \cite{cfks} follows by expanding the three gradient squares and using $\sum_j\chi_j^2=1$:
\begin{equation}
 \begin{gathered}q_h[v]=\sum_{j=0,\pm}q_h[\chi_jv]
 -\tfrac12\int |v|^2\sum_j|\nabla\chi_j|^2,\\
 \tfrac12\sum_j|\nabla\chi_j|^2\le\frac{\pi^2}{8R}.\end{gathered}
\end{equation}
The near pieces have energy per squared norm at least $-1/2-2/R$ by the hydrogen bound and $R-2L\ge R/2$. On the support of $\chi_0$ the potential is at least $-2/L\ge-1/4$. This proves the form inequality
\begin{equation}
 h\ge-\tfrac12-4/R+\tfrac14\chi_0^2 .\label{eq:ims}
\end{equation}
For the upper bound take $a_\pm=\pi^{-1/2}\exp(-r_\pm)$. The squared norm of each $\chi_\pm a_\pm$ exceeds $1/2$ by integration inside radius $L$. The excess above the isolated atomic ground energy after normalization is
\begin{equation}
 \frac{\int a_\pm^2|\nabla\chi_\pm|^2}{2\|\chi_\pm a_\pm\|^2}
 \le\frac{\pi^2}{4R}<\frac3R.
\end{equation}
Use a product on opposite centers and drop the remaining attractions. On this support $W\le1/(R-4L)\le2/R$. Symmetrizing gives the same energy by disjoint support. Thus $E\le-1+8/R<e$.

The Coulomb terms are infinitesimally operator bounded relative to the free kinetic energy by Hardy inequalities, using relative coordinates for $W$. The operator and form domains are $H^2$ and $H^1$. By the Hunziker--van Winter--Zhislin theorem \cite{cfks} the bottom of the essential spectrum is $\min(e,0)=e$. Positivity improvement of the scalar heat semigroup makes the isolated ground state simple and positive. It is symmetric under exchange and joint reflection in the midplane. This gives the spatial singlet state and the required balanced partition.

Applying Eq.~(\ref{eq:ims}) to both particles yields
\begin{equation}
 \langle W\rangle+\tfrac14\langle\chi_0(x)^2+\chi_0(y)^2\rangle\le16/R .
\end{equation}
If either electron is outside both near balls, its $\chi_0$ equals one. If both are inside and on the same side, $W\ge1/(4L)$. Hence
\begin{equation}
 D\le64/R+4L\langle W\rangle\le64/R+64/\sqrt R\to0.
\end{equation}
Also $E=2q_h[g]+\tc+\langle W\rangle$ and $0\le\tc\le E-2e\le16/R$.

\setcounter{equation}{0}
\renewcommand{\theHequation}{appB.\arabic{equation}}\renewcommand{\theequation}{B\arabic{equation}}
\lead{Appendix B. Gap bounds and discrete KS levels}
To apply Eq.~(\ref{eq:gap}) we need a continuous, positive $g$. The local Schr\"odinger representation in Sec.~S1 of Ref.~\cite{sm} also requires $g\in H^2_{\rm loc}$. The molecular eigenfunction belongs to $H^2_x(L^2_y)$, so $g$ is continuous by Sobolev embedding. Each inverse distance has free heat-kernel average bounded by $C t^{-1/2}$ uniformly in the initial position, which gives the local Kato condition. The Harnack inequality \cite{as} gives a positive lower bound for $\Psi$ on compact sets. Taking a product of a compact $x$ region with a fixed closed ball of positive volume in $y$ proves the corresponding property of $g$. Locally $\nabla_x\Psi\in L^4_x(L^2_y)$ by Sobolev embedding and interpolation. Differentiating the Hilbert norm twice therefore gives $g\in H^2_{\rm loc}$.

Write $\E(f)=\frac12\int p|\nabla f|^2$, so that $Q_f=\E(f)/\V_p f$. For smooth compactly supported real $f$, testing the ground-state equation against $f^2\Psi$ gives
\begin{equation}
 \E(f)=q_{H-E}[f(x)\Psi]\ \ge\ \gamma_R \V_p f .
 \label{eq:many}
\end{equation}
The gap $\gamma_R>0$ above $E$ is taken in the full scalar space at fixed $R$, since $f(x)\Psi$ need not be exchange symmetric. Approximating $f$ in the weighted form norm makes $f(x)\Psi$ Cauchy in the full form norm by the identity itself. Closure therefore extends Eq.~(\ref{eq:many}) to the domain of Eq.~(\ref{eq:gap}).

Exchange symmetry refines this estimate for a singlet ground state of any spin-independent local two-electron Hamiltonian. Let $\Delta_S$ and $\Delta_T$ denote the excitation thresholds in the symmetric spatial sector orthogonal to $\Psi$ and in the antisymmetric sector. For a centered multiplier $f$, put $c_f=\langle f(x)f(y)\rangle_\Psi/\V_p f$. Then
\begin{equation}
 Q_f\ge \tfrac12(1+c_f)\Delta_S+\tfrac12(1-c_f)\Delta_T .
 \label{eq:sectors}
\end{equation}
To see this, write $f(x)\Psi=F_++F_-$ with $F_\pm=[f(x)\pm f(y)]\Psi/2$. Exchange symmetry eliminates the cross term of the excitation form. Since $F_+\perp\Psi$ and $\|F_\pm\|^2=(1\pm c_f)\V_p f/2$, bounding the two terms by $\Delta_S\|F_+\|^2$ and $\Delta_T\|F_-\|^2$ from below proves Eq.~(\ref{eq:sectors}). Taking the infimum over $f$ and using Eq.~(\ref{eq:main}) gives $\min(\Delta_S,\Delta_T)\le\ks\le\tc/\beta(D)$ for $\beta(D)>0$. Section S8 of Ref.~\cite{sm} evaluates the two sectors at $7$ bohr.

For an upper bound let $z_x$ be the coordinate of $x$ along the bond and clip $4z_x/R$ to $[-1,1]$, obtaining an odd function $f_0$. On either near ball it equals the corresponding sign. Therefore for $R>64$,
\begin{equation}
 0<\gamma_R\le\ks\le\frac{\E(f_0)}{\V_p f_0}
 \le\frac{8}{R^2(1-64/R)}.
\end{equation}
The two lowest spatial levels are discrete for $R\ge256$ by the localization argument of Sec.~S8 of Ref.~\cite{sm}.

\lead{Appendix C. Exponential gap and algebraic kinetic cost}
Let $d(x)=\min(r_+,r_-)$ and fix $0<\lambda<1$. The localized hydrogen functions of Appendix A and Eq.~(\ref{eq:ims}) imply $e\to-1/2$, and $E\to-1$ by Appendix A, so $e-E\to1/2$. Use the multiplier $f=\zeta(d)e^{\lambda\min(d,M)}$ in Eq.~(\ref{eq:many}), where $\zeta$ vanishes up to a fixed $L_0$, rises smoothly to one by $L_0+1$ and $M>L_0+1$. Since $h_y\ge e$ and $W\ge0$,
\[
 (e-E-2/L_0)\int f^2p\le\tfrac12\int p|\nabla f|^2.
\]
Choose $L_0$ so that for all large $R$ the coefficient exceeds $\lambda^2/2$ by a fixed positive amount. Off the transition shell $|\nabla f|\le\lambda f$, and on it the derivative is uniformly bounded in $M,R$. Absorption and monotone convergence yield $\int e^{2\lambda d}p\le C_\lambda$. In the slab $|z_x|\le1$ the distance is at least $R/2-1$. A smooth odd multiplier equal to the corresponding sign outside the slab has variance tending to one and gradient cost $O(e^{-\lambda R})$. This proves the gap estimate.

For the kinetic estimate use coordinates $s=x-\mathbf R_-$ and $t=y-\mathbf R_+$. To isolate the transverse dipole coupling we approximate $\Psi$ by a product near opposite nuclei. This requires a uniform lower bound on $\Psi$ in a fixed product of small boxes $\Omega_s\times\Omega_t$ in these coordinates, away from both origins. The exponential moment confines all but an arbitrarily small fraction of the mass to fixed balls about the nuclei. Since $D\to0$, exchange symmetry then guarantees a positive fraction in the product of balls with $x$ near $\mathbf R_-$ and $y$ near $\mathbf R_+$. The kinetic energy is uniformly bounded by the energy equation and Hardy's inequality, since the attractions are bounded in expectation by a constant times $\sqrt T$. Removing balls of radius $\epsilon$ about the origins costs $O(\epsilon^2)$ in mass by the same inequality. Fix small $\epsilon$. On a slightly enlarged product of the remaining annuli the potential and energy are uniformly bounded. The supremum of $\Psi^2$ on the product of annuli is at least the retained mass divided by its volume. An interior Harnack chain \cite{as} thus gives $\Psi\ge c_0>0$ on the boxes. The translated domain and the coefficient bound are independent of $R$ (Sec.~S9 of Ref.~\cite{sm} gives the constants). Choose boxes centered on the bond axis, invariant under reversal of a transverse coordinate, indexed by 1.

In the following formulas functions are translated to these coordinates. In particular $g\ge c_1>0$ on $\Omega_s$. Average $u(s)=\Psi(s,\cdot)/g(s)$ over $\Omega_s$ with ordinary volume measure to obtain $b(t)$. The Hilbert-space Poincaré inequality on $\Omega_s$ and Eq.~(\ref{eq:conditional}) imply
\[
 \|u-b\|_{L^2(\Omega_s;L^2_t)}\le C\sqrt{\tc},\quad
 \|\Psi-gb\|_{L^1(\Omega_s\times\Omega_t)}\le C'\sqrt{\tc}.
\]
The second estimate uses Cauchy--Schwarz and $\|g\|_2=1$. Also $\|b\|_2\le1$ and $b\ge c_0|\Omega_s|^{-1}\int_{\Omega_s}g^{-1}\ge c_2>0$ on $\Omega_t$.

Joint transverse reflection leaves the positive ground state invariant. Thus $g$ and $b$ are separately even in their first coordinates. Take $F(s)=s_1\xi_s(s)$ and $G(t)=t_1\xi_t(t)$ with nonzero, smooth, nonnegative bumps of compact support in the respective boxes, even in that coordinate. The integrals of $Fg$ and $Gb$ vanish. Their vector first moments are parallel to the first axis and bounded below in magnitude by positivity. Normalize both moments to the same transverse unit vector, preserving uniform bounds on the probes and their first two derivatives.

In $0=\langle\Psi,(H-E)FG\rangle$ replacing $\Psi$ by $gb$ now costs $O(\sqrt{\tc})$, since $(H-E)FG$ is uniformly bounded on its support. For the product $gb$, every one-body term contains either $\int Fg$ or $\int Gb$ and hence vanishes. The parts of $W=|R\hat z+t-s|^{-1}$ depending on only one variable vanish after integration as well. Its first mixed term is
\[
 R^{-3}s^{\mathsf T}(I-3\hat z\hat z^{\mathsf T})t .
\]
The normalized transverse moments give exactly $R^{-3}$, and the integrated remainder is $O(R^{-4})$ on the fixed boxes. Hence $R^{-3}\le C\sqrt{\tc}+O(R^{-4})$, as asserted.

\lead{Appendix D. Sharpness at a fixed number variance}
Let $p(x)=\mu(z)\gamma(x_\perp)$, with a fixed Gaussian $\gamma$ and an even probability density $\mu$ equal to $\epsilon/Z$ on $[-1,1]$. Over an interval of width $\epsilon$ at either end, join this plateau smoothly to fixed positive lobes with exponential tails before normalizing by $Z$. Clip $z$ to $[-1,1]$ to obtain $\ell(z)$. Then $J=\int\mu |\ell'|^2=2\epsilon/Z$. The gap of the product density is the lesser of the longitudinal and Gaussian gaps, and $2\ks/J\to1$ by the one-dimensional estimate in Sec.~S6 of Ref.~\cite{sm}.

For $0<t<\pi/4$ put $c=\cos(t\ell)$ and $s=\sin(t\ell)$. With $\eta=\pm1$ and averages over $\mu$, set
\[
 \frac{\Psi(x,y)}{g(x)g(y)}
 =\frac{c(z_x)c(z_y)}{\sqrt{\av{c^2}}}
 +\eta\frac{s(z_x)s(z_y)}{\sqrt{\av{s^2}}}.
\]
Parity gives orthonormal partner orbitals. Their coefficients $c(z_x),\eta s(z_x)$ have unit norm, so the marginal is $p$ and $\tc=t^2J$. For the partition at zero the same-side probability tends to $(1+\eta\sin 2t)/2$, since the mass of the interval $[-1,1]$ vanishes. For fixed $D\ne1/2$ in $(0,1)$ choose $\eta=\operatorname{sgn}(2D-1)$. Continuity gives the exact $D$ at $t_\epsilon\to|\arcsin(2D-1)|/2$, hence $\tc/\ks\to\beta(D)$. At $D=1/2$ use the product state.

\begin{thebibliography}{99}
\bibitem{baer} E. J. Baerends, \href{https://doi.org/10.1103/physrevlett.87.133004}{Exact Exchange-Correlation Treatment of Dissociated $\mathrm{H}_2$ in Density Functional Theory}, Phys. Rev. Lett. \textbf{87}, 133004 (2001).
\bibitem{fuchs} M. Fuchs, Y.-M. Niquet, X. Gonze, and K. Burke, \href{https://doi.org/10.1063/1.1858371}{Describing static correlation in bond dissociation by Kohn--Sham density functional theory}, J. Chem. Phys. \textbf{122}, 094116 (2005).
\bibitem{hel} N. Helbig, I. V. Tokatly, and A. Rubio, \href{https://doi.org/10.1063/1.3271392}{Exact Kohn--Sham potential of strongly correlated finite systems}, J. Chem. Phys. \textbf{131}, 224105 (2009).
\bibitem{ks} W. Kohn and L. J. Sham, \href{https://doi.org/10.1103/physrev.140.a1133}{Self-Consistent Equations Including Exchange and Correlation Effects}, Phys. Rev. \textbf{140}, A1133 (1965).
\bibitem{lp} M. Levy and J. P. Perdew, \href{https://doi.org/10.1103/physreva.32.2010}{Hellmann-Feynman, virial, and scaling requisites for the exact universal density functionals. Shape of the correlation potential and diamagnetic susceptibility for atoms}, Phys. Rev. A \textbf{32}, 2010 (1985).
\bibitem{ug} C. J. Umrigar and X. Gonze, \href{https://doi.org/10.1103/physreva.50.3827}{Accurate exchange-correlation potentials and total-energy components for the helium isoelectronic series}, Phys. Rev. A \textbf{50}, 3827 (1994).
\bibitem{t09} A. M. Teale, S. Coriani, and T. Helgaker, \href{https://doi.org/10.1063/1.3082285}{The calculation of adiabatic-connection curves from full configuration-interaction densities: Two-electron systems}, J. Chem. Phys. \textbf{130}, 104111 (2009).
\bibitem{t10} A. M. Teale, S. Coriani, and T. Helgaker, \href{https://doi.org/10.1063/1.3380834}{Accurate calculation and modeling of the adiabatic connection in density functional theory}, J. Chem. Phys. \textbf{132}, 164115 (2010).
\bibitem{bbs} M. A. Buijse, E. J. Baerends, and J. G. Snijders, \href{https://doi.org/10.1103/physreva.40.4190}{Analysis of correlation in terms of exact local potentials: Applications to two-electron systems}, Phys. Rev. A \textbf{40}, 4190 (1989).
\bibitem{gb} O. V. Gritsenko and E. J. Baerends, \href{https://doi.org/10.1103/physreva.54.1957}{Effect of molecular dissociation on the exchange-correlation Kohn-Sham potential}, Phys. Rev. A \textbf{54}, 1957 (1996).
\bibitem{hunter} G. Hunter, \href{https://doi.org/10.1002/qua.560090205}{Conditional probability amplitudes in wave mechanics}, Int. J. Quantum Chem. \textbf{9}, 237 (1975).
\bibitem{p6} S. Giarrusso and P. Gori-Giorgi, \href{https://doi.org/10.1021/acs.jpca.9b10538}{Exchange-Correlation Energy Densities and Response Potentials: Connection between Two Definitions and Analytical Model for the Strong-Coupling Limit of a Stretched Bond}, J. Phys. Chem. A \textbf{124}, 2473 (2020).
\bibitem{kks} J. Kocák, E. Kraisler, and A. Schild, \href{https://doi.org/10.1103/physrevresearch.5.013016}{Geometric potential of the exact electron factorization: Meaning, significance, and application}, Phys. Rev. Research \textbf{5}, 013016 (2023).
\bibitem{gvg} O. V. Gritsenko, S. J. A. van Gisbergen, A. G\"orling, and E. J. Baerends, \href{https://doi.org/10.1063/1.1318750}{Excitation energies of dissociating $\mathrm H_2$: A problematic case for the adiabatic approximation of time-dependent density functional theory}, J. Chem. Phys. \textbf{113}, 8478 (2000).
\bibitem{tmm} D. G. Tempel, T. J. Mart\'inez, and N. T. Maitra, \href{https://doi.org/10.1021/ct800535c}{Revisiting molecular dissociation in density functional theory: A simple model}, J. Chem. Theory Comput. \textbf{5}, 770 (2009).
\bibitem{car} D. J. Carrascal, J. Ferrer, J. C. Smith, and K. Burke, \href{https://doi.org/10.1088/0953-8984/27/39/393001}{The Hubbard dimer: a density functional case study of a many-body problem}, J. Phys.: Condens. Matter \textbf{27}, 393001 (2015).
\bibitem{GP} S. Giarrusso and A. Pribram-Jones, \href{https://doi.org/10.1063/5.0097095}{Comparing correlation components and approximations in Hartree–Fock and Kohn–Sham theories via an analytical test case study}, J. Chem. Phys. \textbf{157}, 054102 (2022).
\bibitem{Savin} A. Savin, C. J. Umrigar, and X. Gonze, \href{https://doi.org/10.1016/s0009-2614(98)00316-9}{Relationship of Kohn–Sham eigenvalues to excitation energies}, Chem. Phys. Lett. \textbf{288}, 391 (1998).
\bibitem{BA} E. J. Baerends, O. V. Gritsenko, and R. van Meer, \href{https://doi.org/10.1039/c3cp52547c}{The Kohn–Sham gap, the fundamental gap and the optical gap: the physical meaning of occupied and virtual Kohn–Sham orbital energies}, Phys. Chem. Chem. Phys. \textbf{15}, 16408 (2013).
\bibitem{Feyn} R. P. Feynman, \href{https://doi.org/10.1103/physrev.94.262}{Atomic Theory of the Two-Fluid Model of Liquid Helium}, Phys. Rev. \textbf{94}, 262 (1954).
\bibitem{poin} D. Bakry, I. Gentil, and M. Ledoux, \href{https://doi.org/10.1007/978-3-319-00227-9_4}{Poincaré Inequalities}, in \textit{Analysis and Geometry of Markov Diffusion Operators} (Springer, 2014), Chap.~4.
\bibitem{sm} See Supplemental Material at [URL will be inserted by publisher] for the density form, dimer comparison, sharpness proof, constants in the kinetic lower bound, spectral estimates, and numerical methods and data, including Refs.~\cite{pyscf,dun,ken,pach,BB}.
\bibitem{frad} X. Fradera, M. A. Austen, and R. F. W. Bader, \href{https://doi.org/10.1021/jp983362q}{The Lewis Model and Beyond}, J. Phys. Chem. A \textbf{103}, 304 (1999).
\bibitem{aim} Á. Martín Pendás, E. Francisco, D. Suárez, A. Costales, N. Díaz, J. Munárriz, T. Rocha-Rinza, and J. M. Guevara-Vela, \href{https://doi.org/10.1039/d2cp05540f}{Atoms in molecules in real space: a fertile field for chemical bonding}, Phys. Chem. Chem. Phys. \textbf{25}, 10231 (2023).
\bibitem{Woot} W. K. Wootters, \href{https://doi.org/10.1103/physrevd.23.357}{Statistical distance and Hilbert space}, Phys. Rev. D \textbf{23}, 357 (1981).
\bibitem{companion} M. Jo, \textit{Correlation energy lost by fixing the Hartree--Fock density in a resonant three-center ion} (companion manuscript, unpublished).
\bibitem{inv2} Y. Shi and A. Wasserman, \href{https://doi.org/10.1021/acs.jpclett.1c00752}{Inverse Kohn--Sham Density Functional Theory: Progress and Challenges}, J. Phys. Chem. Lett. \textbf{12}, 5308 (2021).
\bibitem{p2} J. Erhard, E. Trushin, and A. Görling, \href{https://doi.org/10.1063/5.0087356}{Numerically stable inversion approach to construct Kohn--Sham potentials for given electron densities within a Gaussian basis set framework}, J. Chem. Phys. \textbf{156}, 204124 (2022).
\bibitem{Strom} M. D. Strømsheim, N. Kumar, S. Coriani, E. Sagvolden, A. M. Teale, and T. Helgaker, \href{https://doi.org/10.1063/1.3660357}{Dispersion interactions in density-functional theory: An adiabatic-connection analysis}, J. Chem. Phys. \textbf{135}, 194109 (2011).
\bibitem{Kooi} D. P. Kooi and P. Gori-Giorgi, \href{https://doi.org/10.1021/acs.jpclett.9b00469}{A variational approach to London dispersion interactions without density distortion}, J. Phys. Chem. Lett. \textbf{10}, 1537 (2019).
\bibitem{Yan} Z. C. Yan, J. F. Babb, A. Dalgarno, and G. W. F. Drake, \href{https://doi.org/10.1103/physreva.54.2824}{Variational calculations of dispersion coefficients for interactions among H, He, and Li atoms}, Phys. Rev. A \textbf{54}, 2824 (1996).
\bibitem{MB} J. Mitroy and M. W. J. Bromley, \href{https://doi.org/10.1103/PhysRevA.71.032709}{Higher-order $C_n$ dispersion coefficients for hydrogen}, Phys. Rev. A \textbf{71}, 032709 (2005).
\bibitem{HHO} M. Hoffmann-Ostenhof and T. Hoffmann-Ostenhof, \href{https://doi.org/10.1103/physreva.16.1782}{``Schrödinger inequalities'' and asymptotic behavior of the electron density of atoms and molecules}, Phys. Rev. A \textbf{16}, 1782 (1977).
\bibitem{LPS} M. Levy, J. P. Perdew, and V. Sahni, \href{https://doi.org/10.1103/physreva.30.2745}{Exact differential equation for the density and ionization energy of a many-particle system}, Phys. Rev. A \textbf{30}, 2745 (1984).
\bibitem{data} M. Jo, \href{https://doi.org/10.5281/zenodo.25614613}{Data and code for ``Charge Fluctuations and the Kohn--Sham Gap in a Breaking Bond''}, Zenodo (2026), doi:10.5281/zenodo.25614613.
\bibitem{cfks} H. L. Cycon, R. G. Froese, W. Kirsch, and B. Simon, \href{https://doi.org/10.1007/978-3-540-77522-5}{\textit{Schr\"odinger Operators with Application to Quantum Mechanics and Global Geometry}} (Springer, Berlin, 1987).
\bibitem{as} M. Aizenman and B. Simon, \href{https://doi.org/10.1002/cpa.3160350206}{Brownian motion and Harnack inequality for Schrödinger operators}, Commun. Pure Appl. Math. \textbf{35}, 209 (1982).
\bibitem{pyscf} Q. Sun \textit{et al.}, \href{https://doi.org/10.1063/5.0006074}{Recent developments in the PySCF program package}, J. Chem. Phys. \textbf{153}, 024109 (2020).
\bibitem{dun} T. H. Dunning, Jr., \href{https://doi.org/10.1063/1.456153}{Gaussian basis sets for use in correlated molecular calculations. I. The atoms boron through neon and hydrogen}, J. Chem. Phys. \textbf{90}, 1007 (1989).
\bibitem{ken} R. A. Kendall, T. H. Dunning, Jr., and R. J. Harrison, \href{https://doi.org/10.1063/1.462569}{Electron affinities of the first-row atoms revisited. Systematic basis sets and wave functions}, J. Chem. Phys. \textbf{96}, 6796 (1992).
\bibitem{pach} K. Pachucki, \href{https://doi.org/10.1103/physreva.82.032509}{Born-Oppenheimer potential for $\mathrm{H}_2$}, Phys. Rev. A \textbf{82}, 032509 (2010).
\bibitem{BB} S. F. Boys and F. Bernardi, \href{https://doi.org/10.1080/00268977000101561}{The calculation of small molecular interactions by the differences of separate total energies. Some procedures with reduced errors}, Mol. Phys. \textbf{19}, 553 (1970).
\end{thebibliography}
\end{document}


\begin{center}
{\large Supplemental Material for}\\[5pt]
{\Large\bfseries \papertitle\par}
\medskip
\AuthorName\\
{\small\AuthorDepartment, \AuthorCity\\\AuthorMail}
\end{center}
\section*{S1. Counting statistics and the density form}
All coordinates are spatial. We use a normalized real symmetric $\Psi\in H^1(\R^6)$,
$p(x)=\|\Psi(x,\cdot)\|_y^2$, and $g=\sqrt p$, assumed continuous and locally bounded away from zero. The variance of a real function is $\V_p f=\int p f^2-(\int pf)^2$. For a measurable partition $A,B$ of equal $p$-mass, $N_A=\mathbf1_A(x)+\mathbf1_A(y)$ has mean one. Thus
\begin{equation}
 D=\EE(N_A-1)^2=P(AA)+P(BB)=2P(AA).
\end{equation}
Here $P(AA)=P(BB)$ follows by subtracting the two mean populations. Equivalently, for the ordered pair density $n_2=2|\Psi|^2$, $D=\int_{A\times A}n_2$. The KS singlet has independent positions with density $p$, giving $D_{\rm KS}=1/2$.

Set $u=\Psi/g$. Local Sobolev differentiation in $L^2_y$ gives
$\langle u,\partial_i u\rangle_y=0$. For a complex amplitude its real part vanishes, which suffices for the kinetic identity. Since the two one-electron kinetic energies agree,
\begin{equation}
 \langle T\rangle=\int\|\nabla_x\Psi\|_y^2\dd x
 =\int|\nabla g|^2\dd x+\int p\|\nabla u\|_y^2\dd x .
\end{equation}
For $c=\|\mathbf1_Au\|_y$, $s=\|\mathbf1_Bu\|_y$ the norm chain rule gives
$|\nabla c|^2+|\nabla s|^2\le\|\nabla u\|_y^2$. The polar angle $\alpha$ is smooth as a coordinate on a neighborhood of the closed quarter circle, so the left side equals $|\nabla\alpha|^2$ even when an endpoint is attained, in the weak derivative sense.

The form $\E(f)=\frac12\int p|\nabla f|^2$ has domain
\begin{equation}
 \mathcal F=\left\{f\in H^1_{\rm loc}(\R^3):\int p(|f|^2+|\nabla f|^2)<\infty\right\}.
\end{equation}
It is closed by local equivalence to the ordinary Sobolev norm and completeness of the weighted spaces. Cutoff followed by mollification makes $C_c^\infty$ a form core. In particular $\alpha\in\mathcal F$. Multiplication by $g$ maps $L^2(p\,dx)$ unitarily to $L^2(dx)$ and carries constants to the ground orbital. If $g\in H^2_{\rm loc}$, integration by parts yields
\begin{equation}
 q_s[gf]=\E(f),\qquad h_s=-\tfrac12\Delta+\frac{\Delta g}{2g}.
\end{equation}
We set the occupied eigenvalue to zero. The potential belongs to $L^2_{\rm loc}$, so the form is continuous under $H^1$ approximation on fixed compact supports by $H^1\subset L^4$ in three dimensions. For smooth compactly supported $f$, $gf$ admits such approximations. Conversely a smooth compactly supported orbital divided by $g$ lies in $\mathcal F$. The transformed form thus gives the Friedrichs realization. The gap is its infimum on normalized orbitals orthogonal to $g$.

\newpage
\section*{S2. Fixed-variance comparison with the Hubbard dimer}
We use the site-occupation formulation of Carrascal \textit{et al.} \cite{car} and give the diagonalization to fix the hopping convention.

Let $K=-t\sum_\sigma(c^\dagger_{A\sigma}c_{B\sigma}+c^\dagger_{B\sigma}c_{A\sigma})$, $t>0$. Add a repulsion $U\ge0$ for double occupation. At zero bias and with two electrons the ground-state block in the covalent singlet and even ionic singlet basis is
\begin{equation}
 H_{\rm even}=\begin{pmatrix}0&-2t\\-2t&U\end{pmatrix},
 \qquad E_0=(U-\sqrt{U^2+16t^2})/2 .
\end{equation}
The odd ionic singlet and triplets have energies $U$ and zero. Differentiating $E_0$ with respect to $U$ gives the probability of double occupancy and hence the number variance. Differentiation with respect to $t$ gives the hopping energy.
\begin{equation}
 D=\tfrac12(1-U/\sqrt{U^2+16t^2}),\qquad
 T=t\partial_t E_0=-8t^2/\sqrt{U^2+16t^2}.
\end{equation}
The KS orbital is the bonding combination, so $T_s=-2t$ and $\ks=2t$. Consequently
\begin{equation}
 \frac{T-T_s}{\ks}=1-\frac{1}{\sqrt{1+[U/(4t)]^2}}
 =1-2\sqrt{D(1-D)}=C(D).
\end{equation}
Every $0<D<1/2$ fixes a unique positive $U/(4t)$. The separation $\beta(D)-C(D)$ follows from $\sin(\theta/2)<\theta/2$ and isolates the effect of replacing a continuous angular path by one hop. For small $\theta=\arcsin(1-2D)$ the separation starts at $\theta^4/24$. As $D\to0$, it tends to $\pi^2/8-1$. 

\paragraph{Unequal sites.}
A static bias generally changes the site means and invalidates the identification of $D$ above. The ceiling of unity still holds for the real two-site ground state with the same hopping in the KS system. For site means $n_A+n_B=2$ the occupied orbital has components $\sqrt{n_i/2}$, $T_s=-2t\sqrt{n_A n_B}$ and $\ks=2t/\sqrt{n_A n_B}$ by diagonalizing the two-by-two KS matrix. The interacting hopping expectation is nonpositive because changing the phase on one site reverses $K$ without changing the diagonal terms. Hence $(T-T_s)/\ks\le n_A n_B\le1$. The figures show the symmetric dimer.

\newpage
\section*{S3. Wave functions, basis sets and integration}
For a singlet with amplitude matrix $\mathbf C$ in orthonormal orbitals, let $U$ contain the orbital coefficients in the atomic basis. The numerical archive \cite{data} includes $U\mathbf C$ for the one-electron density and $G=U\mathbf CU^T$ for pair observables, together with the inputs and scripts for the tables and figures. Transforming $\mathbf C$ along with the orbitals leaves $G$ invariant under sign changes and orthogonal rotations in degenerate subspaces. We therefore use $G$ for the half-space integrals.

We diagonalized the two-electron singlet Hamiltonian in each finite orbital space. Starting with eigenvectors of the one-body operator in $D_{2h}$ symmetry blocks, we included all symmetrized orbital pairs in the totally symmetric representation $A_g$. The Coulomb integrals were transformed from atomic orbitals (AOs) using PySCF \cite{pyscf}. We used the point nuclei and bare Coulomb repulsion of Appendix~A of the Letter.

We used aug-cc-pVQZ (QZ) and aug-cc-pV5Z (5Z) on the two atoms \cite{dun,ken}. A suffix m denotes midbond functions, uncontracted $s,p,d$ shells on a charge-free center at the bond midpoint with exponents $0.08,0.24,0.72,2.16$ in each channel (atomic units). The reference curves use 5Zm. In two further bases, denoted QZs and 5Zs, we replaced all atomic $s$ shells of QZm and 5Zm, respectively, by 23 uncontracted Gaussians with exponents $0.012(2.10)^j$, $j=0,\ldots,22$. The archive labels the six bases QZ, 5Z, QZm, 5Zm, QZs and 5Zs as Q, V, Qm, Vm, C and X.

Let $Y(x)$ be the row of coefficients of $\Psi(x,\cdot)$ in an orthonormal orbital basis. If $U$ contains the one-body eigenvectors in AO coordinates and $\mathbf C$ is the symmetric pair coefficient matrix with Frobenius norm one, then $Y(x)=\mathrm{AO}(x)U\mathbf C$. We integrate
\begin{equation}
 p=Y Y^{\mathsf T},\qquad
 \tc=\int\sum_{i=1}^3\left\|\partial_iY-
       Y\frac{Y\cdot\partial_iY}{p}\right\|^2\dd x .
\end{equation}
This avoids subtracting two large kinetic energies. The derivative components include the direction normal to the chosen meridian. At $a=R/2$ we use prolate coordinates $\mu=1+t/[a(1-t)]$, $0<t<1$, $-1<\nu<1$, $z=a\mu\nu$, $\rho=a\sqrt{(\mu^2-1)(1-\nu^2)}$ with transverse radius $\rho$. The volume element is $a^3(\mu^2-\nu^2)\dd\mu\dd\nu\dd\phi$. The main series through 10 bohr uses Gauss--Legendre orders $(160,144)$. Orders $(108,90)$ test the meridional integral. Both have $a\mu<55$.

For the odd axial Ritz calculation the trial span consists of products of Legendre polynomials
\begin{equation}
 P_i(\tanh(0.32z))P_j((\rho^2-6)/(\rho^2+6)),
 \qquad i=1,3,\ldots,d,\quad j=0,\ldots,l .
\end{equation}
We used $(d,l)=(15,4),(19,5),(25,6)$ and report the last for the main series through 10 bohr. The long-bond calculations in Sec.~S7 use $(31,7)$. The single trial $f=\tanh z$ gives $Q=\int p\,\mathrm{sech}^4 z/(2\int p\tanh^2 z)$. Both variational comparisons concern the chosen density with exact integrations.

For $D$ and the angle $\alpha$, the partner overlap matrix on each half-space gives the squared restricted row norms by a quadratic contraction with $Y$. Dividing by $p$ gives the conditional probabilities. We integrated the two sides separately, using azimuthal Fourier quadrature for the partner coordinate ($2l_{\max}+1$ equally spaced nodes for maximum AO angular momentum $l_{\max}$). Meridional orders $100\times80$ and $148\times128$ changed $2\V_p\alpha$ and $\beta(D)$ by less than $6\times10^{-11}$ over 42 basis--distance pairs with half-space integrals (a subset of the 63 pairs used for the energy comparison).

\newpage
\section*{S4. Basis and discretization tests}
Changing the orbital basis changes both the pair state and the density. Grid and Ritz-space refinements probe the numerical error at a given density. The digits in Tables S1 and S2 resolve these comparisons. A complete-basis error estimate for the molecular wave function is unavailable.

The energy comparison covers 15 distances each for QZm, 5Zm and QZs, 13 for 5Z and 5 for 5Zs, giving 63 basis--distance pairs. For $R=5,7,10$ bohr, the 5Z basis, which has no midbond functions, gives $(T,T_s)$ in hartree of $(0.9753,0.9529)$, $(0.9983,0.9935)$ and $(0.9999,0.9996)$ at four decimal places, consistent with Table IV of Ref.~\cite{t09}. These entries test $T$ and $T_s$ only.

\begin{table}[!ht]
\centering
\caption{Crossing of the computed $T_c/\kappa_s^{\rm Ritz}$ ratios. Entries are dimensionless except the interpolated distance $R_\times$ in bohr.}
\begin{tabular}{lrrr}\toprule
Basis & $T_c/\kappa_s^{\rm Ritz}$ at $5.40$ & $T_c/\kappa_s^{\rm Ritz}$ at $5.45$ & $R_\times$\\\midrule
QZm & 0.994491 & 1.004051 & 5.4288 \\
5Zm & 0.994382 & 1.003946 & 5.4294 \\
QZs & 0.994464 & 1.004023 & 5.4290 \\
5Zs & 0.994370 & 1.003933 & 5.4294 \\
\bottomrule\end{tabular}
\end{table}

A cylindrical finite-volume discretization uses geometric means of adjacent densities at faces, cylindrical mass weights and natural outer boundaries at $\rho=8$ and $z=R/2+8$ with an additional padding check at 10. At the midplane we test both parities. For angular index $|m|=1$ the additional term is $1/(2\rho^2)$, increasing as $m^2$ for higher modes. The first odd axial estimate lies below both the first excited even axial and the lowest $|m|=1$ estimates at each sampled separation. With nominal spacings $1/8,1/16,1/32$ the extrapolation $(4k_{1/32}-k_{1/16})/3$ differs from the 5Zm Ritz values by less than $9\times10^{-5}$ in relative terms from 4 to 10 bohr, and by less than $7\times10^{-6}$ at 5.40 and 5.45 bohr. Both discretizations use the same density. In each basis of Table S1, going from orders $(108,90)$ with $(d,l)=(15,4)$ to $(160,144)$ with $(25,6)$ raises $T_c/\kappa_s^{\rm Ritz}$ at these two distances by less than $1.3\times10^{-4}$. At 5.45 bohr the ratio exceeds one by at least $3.9\times10^{-3}$. Over the sampled distances from 4 to 10 bohr the largest spreads across the tested bases were at most $0.00043$ for $2\V_p\alpha$ and $0.00064$ for $\beta(D)$.

\clearpage
\section*{S5. Hydrogen energies and comparison of solvers}

\begin{table}[!ht]
\centering
\caption{Results for aug-cc-pV5Z with midbond functions (5Zm). $E_{\rm BO}=E+1/R$ in hartree. The excess $\delta E$ in microhartree compares matching rows of Table IV of the preprint version of Ref.~\cite{pach} (arXiv:1007.0322). Dashes indicate absent distances, with no interpolation. $T_c$ and $\kappa_s^{\rm Ritz}$ are in millihartree. $r=T_c/\kappa_s^{\rm Ritz}$, $A_\alpha=2\V_p\alpha$. The final column uses the number variance $D$ of the molecule to set the dimer interaction.}
\setlength{\tabcolsep}{3pt}\footnotesize
\begin{tabular}{rrrrrrrrrr}\toprule
$R$ & $E_{\rm BO}$ & $\delta E$ & $T_c$ & $\kappa_s^{\rm Ritz}$ & $D$ & $r$ & $A_\alpha$ & $\beta(D)$ & $C(D)$\\\midrule
4.00 & -1.016354881 & 35.37 & 37.36924 & 62.51523 & 0.110954 & 0.59776 & 0.44964 & 0.39750 & 0.37185 \\
4.50 & -1.007969981 & --- & 30.04831 & 39.25074 & 0.066213 & 0.76555 & 0.61116 & 0.55157 & 0.50269 \\
5.00 & -1.003768493 & 17.17 & 22.34070 & 24.65421 & 0.038458 & 0.90616 & 0.75275 & 0.69151 & 0.61540 \\
5.40 & -1.002050836 & 14.22 & 16.97443 & 17.07033 & 0.024879 & 0.99438 & 0.84562 & 0.78628 & 0.68849 \\
5.45 & -1.001900331 & --- & 16.37337 & 16.30901 & 0.023570 & 1.00395 & 0.85595 & 0.79699 & 0.69659 \\
5.50 & -1.001760877 & --- & 15.78852 & 15.58277 & 0.022333 & 1.01320 & 0.86600 & 0.80745 & 0.70447 \\
6.00 & -1.000823736 & 11.97 & 10.81343 & 9.91755 & 0.013132 & 1.09033 & 0.95268 & 0.89928 & 0.77232 \\
6.50 & -1.000389425 & 11.12 & 7.26088 & 6.34550 & 0.007845 & 1.14426 & 1.01801 & 0.97081 & 0.82355 \\
7.00 & -1.000187202 & 10.71 & 4.81169 & 4.07300 & 0.004756 & 1.18136 & 1.06721 & 1.02639 & 0.86239 \\
7.50 & -1.000091592 & 10.51 & 3.15909 & 2.61787 & 0.002919 & 1.20674 & 1.10448 & 1.06973 & 0.89210 \\
8.00 & -1.000045185 & 10.42 & 2.05969 & 1.68250 & 0.001808 & 1.22418 & 1.13292 & 1.10370 & 0.91504 \\
8.50 & -1.000021796 & 10.38 & 1.33568 & 1.08029 & 0.001127 & 1.23640 & 1.15480 & 1.13046 & 0.93289 \\
9.00 & -1.000009428 & 10.35 & 0.86260 & 0.69265 & 0.000706 & 1.24536 & 1.17175 & 1.15163 & 0.94688 \\
9.50 & -1.000002507 & 10.35 & 0.55536 & 0.44341 & 0.000443 & 1.25246 & 1.18496 & 1.16844 & 0.95790 \\
10.00 & -0.999998398 & 10.36 & 0.35673 & 0.28341 & 0.000278 & 1.25871 & 1.19530 & 1.18183 & 0.96663 \\
\bottomrule\end{tabular}
\end{table}

For a separate check at $R=7$ bohr we used restricted Hartree--Fock orbitals only as a starting basis and diagonalized the full configuration-interaction problem with the general singlet solver of PySCF, without point-group symmetry. This calculation shares no orbitals, pair amplitudes or grids with the primary one. Both procedures use PySCF integrals. We evaluated $T$ from the one-body density matrix and subtracted $T_s=\int|\nabla n|^2/(8n)$ on atom-centered grids of levels 5 and 8. The trial quotient $Q$ was integrated on these grids. We integrated half-space orbital overlaps $M$ on a separate cylindrical product mesh with 11 azimuthal points and piecewise Gauss--Legendre rules of orders 22 and 32 per segment. With real normalized singlet pair matrix $\mathbf C$, $D=2\,\mathrm{Tr}(M\mathbf CM\mathbf C^{\mathsf T})$. The two half-space grids agreed within $10^{-9}$ in $D$.

\begin{table}[!ht]
\centering
\caption{Separate check at 7 bohr without midbond functions.}
\begin{tabular}{lrrrr}\toprule
Basis without midbond functions & $T_c$ (mHa) & $T_c/Q_{\tanh z}$ & $D$ & $\beta(D)$\\\midrule
aug-cc-pVTZ &4.82312 &1.14728 &0.00481504&1.02517\\
aug-cc-pVQZ &4.79113 &1.14681 &0.00476171&1.02628\\\bottomrule
\end{tabular}
\end{table}

On the finer grid the $\tanh z$ quotient lies below $T_c$ in both bases at 7 bohr (Table S3). This test of the ordering requires no unoccupied KS orbital.

\subsection*{Kinetic correlation energy and gap from 7 to 20 bohr}

For the long bond we changed both the eigensolver and the quadrature. In the primary orbital basis (5Zm in Sec.~S3), let $\mathbf C=\mathbf C^T$ denote the spatial pair amplitude in an orthonormal basis of core eigenfunctions. The second calculation iterates on the action
\[
 \mathbf C\ \longmapsto\ h\mathbf C+\mathbf Ch+U^T K[U\mathbf CU^T] U .
\]
Here $h$ is the core Hamiltonian in this basis, $U$ contains its orbital coefficients in the atomic basis, and $K[B]_{ij}=\sum_{kl}(ik|jl)B_{kl}$ uses chemists' notation. Starting with the difference of the first two doubly occupied configurations, we used a Lanczos eigensolver without assembling the pair matrix. The two solvers share the orbital basis and PySCF integrals. The second uses an unpruned grid centered on the two protons with 200 radial and 1202 angular points per center and the $(25,6)$ odd axial space of Sec.~S3.

\begin{table}[!ht]
\centering
\caption{The main calculation and the check with a second eigensolver and an atom-centered grid (5Zm), at $R$ from 7 to 20 bohr.}
\small
\begin{tabular}{r rr rr rr}
\toprule
& \multicolumn{2}{c}{$T_c$ ($\mu$Ha)} & \multicolumn{2}{c}{Gap ($\mu$Ha)} & \multicolumn{2}{c}{$T_c$/gap}\\
\cmidrule(lr){2-3}\cmidrule(lr){4-5}\cmidrule(lr){6-7}
$R$ & Main & Check & Main & Check & Main & Check\\
\midrule
7 & 4811.68650 & 4811.68650 & 4072.99915 & 4072.99915 & 1.1814 & 1.1814 \\
10 & 356.72785 & 356.72785 & 283.40717 & 283.40852 & 1.2587 & 1.2587 \\
12 & 59.72901 & 59.72901 & 46.34178 & 46.34212 & 1.2889 & 1.2889 \\
14 & 9.89093 & 9.89093 & 7.23641 & 7.23653 & 1.3668 & 1.3668 \\
16 & 1.76610 & 1.76610 & 1.09074 & 1.09077 & 1.6192 & 1.6191 \\
18 & 0.42092 & 0.42092 & 0.16959 & 0.16959 & 2.4820 & 2.4819 \\
20 & 0.14780 & 0.14781 & 0.02897 & 0.02892 & 5.1028 & 5.1113 \\
\bottomrule
\end{tabular}
\end{table}

The main columns of Table S4 use Table S2 at 7 bohr and Table S7 at the other distances. Both gaps are Ritz estimates. The two calculations agree within $0.009\%$ in $T_c$ and $0.18\%$ in the gap relative to the main calculation, with the rounding of the second calculation included. These points do not bracket the crossing near 5.43 bohr.

\paragraph{Quadrature and Ritz-space dependence at 20 bohr.}
We held the main pair amplitude fixed and changed only the quadrature and trial space. Table S5 lists the gaps in microhartree. The orders refer to the two prolate coordinates or to radial and angular quadrature on each atom.

\begin{table}[!ht]
\centering
\caption{Ritz gap at 20 bohr (5Zm) in microhartree for two trial spaces $(d,l)$.}
\small
\begin{tabular}{llrr}
\toprule
Grid & Orders & $(25,6)$ & $(31,7)$\\\midrule
Prolate & $210\times200$ & 0.02896673 & 0.02896501\\
Prolate & $300\times280$ & 0.02896673 & 0.02896501\\
Atom centered & $200\times1202$ & 0.02891739 & 0.02839764\\
Atom centered & $300\times2030$ & 0.02896674 & 0.02896418\\
\bottomrule
\end{tabular}
\end{table}

Enlarging the trial space lowers the Ritz value on every grid. The apparently reversed ordering between solvers arises from the quadrature. With the main wave function, the coarser atomic grid alone reproduces the lower check value. Its $(31,7)$ entry lies $2.0\%$ below the prolate one. This is a quadrature error and not a variational gain. Refining that grid brings both trial spaces within $0.004\%$ of their prolate counterparts. Both refined grids give $T_c/\kappa_s^{\rm Ritz}=5.103$ in the larger space.

\begingroup\small
\clearpage
\section*{S6. Attaining the bound in the limit}

We vary the density while holding the number variance $0<D<1$ fixed. To prove sharpness we need an upper bound on $T_c/\ks$, so the trial multiplier in Appendix D must be accompanied by a \emph{lower} bound on the gap. We derive that bound first.

\paragraph{A density with two lobes.}
For $0<\epsilon<1$ let $b=1+\epsilon$. Take a smooth even weight $w_\epsilon(z)$ equal to $\epsilon$ on $[-1,1]$, increasing smoothly to one on $[1,b]$, with flat ends, and equal to $\rho(z-b)$ on $z\ge b$. Here $\rho$ is fixed, smooth, positive, one near zero, and equal to $e^{-z}$ for $z\ge1$. Let $\mu=w_\epsilon/Z$ be its normalization. Take $p=\mu(z)\gamma(x_\perp)$, with $\gamma$ the standard two-dimensional normal density. The orbital $g=\sqrt p$ is a ground state of the local potential $\Delta g/(2g)$ by the ground-state transform. Partition space at $z=0$.

Clip $z$ to $[-1,1]$ to obtain $\ell(z)$. Put $J=\int\mu |\ell'|^2=2\epsilon/Z$ and $L=\int_{-b}^b\mu^{-1}=Z(2/\epsilon+O(1))$. We claim $2\ks/J\to1$. For a longitudinal test $v$ let $I=\int\mu|v'|^2$ and $v_0$ be its two plateau values $v(\pm b)$ extended over the corresponding half-lines. Cauchy--Schwarz bounds their difference by $\sqrt{LI}$. Moreover $\|v-v_0\|_{L^2(\mu)}^2\le C I$. Indeed the middle interval has mass $O(\epsilon)$ and squared error at most $LI$. On each tail, $\rho$ is comparable to the exponential weight, for which integration by parts on finite intervals and Cauchy--Schwarz give, for any $h$ with finite right side,
\[
 \int_0^\infty e^{-z}|h(z)-h(0)|^2 dz
 \le4\int_0^\infty e^{-z}|h'(z)|^2 dz .
\]
Consequently $\sqrt{\V_\mu v}\le(\sqrt L/2+\sqrt C)\sqrt I$. The lower bound on $I/\V_\mu v$ is asymptotic to $4/L\sim J$, and $\ell$ gives the matching upper bound since $\V_\mu\ell\to1$. By conditional variance decomposition the product gap is the lesser of the longitudinal and fixed Gaussian gaps. This proves the claim.

\paragraph{An exchange-symmetric pair.}
For $0<t<\pi/4$ put $c(z)=\cos(t\ell(z))$, $s(z)=\sin(t\ell(z))$, $C_t=\int\mu c^2$, $S_t=\int\mu s^2$. For $\eta=\pm1$ define
\[
 \Psi(x,y)=g(x)g(y)\left[
 \frac{c(z_x)c(z_y)}{\sqrt{C_t}}+
 \eta\frac{s(z_x)s(z_y)}{\sqrt{S_t}}\right].
\]
Parity makes $gc/\sqrt{C_t}$ and $gs/\sqrt{S_t}$ orthonormal. The conditional state has coefficients $c(z_x)$ and $\eta s(z_x)$, so the marginal is exactly $p$ and $T_c=t^2J$. The same-side probability is continuous in $t$ and tends to $(1+\eta\sin 2t)/2$ uniformly on compact subintervals. To see this, the low-density interval has vanishing mass and the bracket for two positions on the same plateau tends to $\cos t+\eta\sin t$.

For $D\ne1/2$, choose $\eta=\operatorname{sgn}(2D-1)$ and $t_*=\tfrac12|\arcsin(2D-1)|$. On a small closed interval around $t_*$ the limiting endpoint values straddle $D$. Continuity gives $t_\epsilon$ attaining exactly $D$ for all sufficiently small $\epsilon$, and uniform convergence and strict monotonicity of the limit imply $t_\epsilon\to t_*$. Hence $T_c/\ks\to2t_*^2=\beta(D)$. The product state gives equality at $D=1/2$. For $D=0,1$ a locally Sobolev angle on connected space would have to take two distinct values and no intermediate values almost everywhere, which is impossible.

\paragraph{Several particles.}
For a normalized finite-energy $N$-particle state with equivalent coordinates and positive continuous $p=n/N$, factor out $\sqrt p$ from the first coordinate, including spin in the conditional Hilbert space. For a fixed orthogonal event projection on the remaining variables define $\alpha$ by the norms of the two components as in the Letter. Using the real part of the differentiated normalization and the density-form gap $\kappa_W$ defined by the infimum in the Letter with this $p$ gives
\[
 T-T_W[n]=\frac N2\int p\|\nabla u\|^2
 \ge N\kappa_W\V_p\alpha,\qquad T_W[n]=\tfrac12\int|\nabla\sqrt n|^2 .
\]
The estimate applies also to continuum bosons. For fermions with several occupied orbitals the left side contains $T_s-T_W$ as well as $T_c$, and $\kappa_W$ is not in general the KS orbital gap.

\clearpage
\section*{S7. Basis dependence of the gap and dispersion comparison}

\begin{table}[!ht]
\centering
\caption{Smallest and largest values over the tested bases from 4 to 10 bohr. $\delta E_{\rm int}$ is in microhartree.}
\small
\begin{tabular}{rr rr rr rr r}\toprule
& &\multicolumn{2}{c}{$T_c$ (mHa)}&\multicolumn{2}{c}{$\kappa_s^{\rm Ritz}$ (mHa)}&\multicolumn{2}{c}{$T_c/\kappa_s^{\rm Ritz}$}&\\
$R$&Bases&Min&Max&Min&Max&Min&Max&$\delta E_{\rm int}$\\\midrule
4.0 & 4 & 37.34691 & 37.37813 & 62.47568 & 62.51523 & 0.59776 & 0.59797 & 24.94 \\
4.5 & 4 & 30.02453 & 30.05486 & 39.22085 & 39.25150 & 0.76552 & 0.76572 & --- \\
5.0 & 4 & 22.31817 & 22.34590 & 24.63215 & 24.65631 & 0.90606 & 0.90630 & 6.73 \\
5.4 & 4 & 16.97380 & 16.97767 & 17.06853 & 17.07172 & 0.99437 & 0.99449 & 3.79 \\
5.45 & 4 & 16.37276 & 16.37632 & 16.30733 & 16.31024 & 1.00393 & 1.00405 & --- \\
5.5 & 4 & 15.76923 & 15.79115 & 15.56685 & 15.58384 & 1.01300 & 1.01330 & --- \\
6.0 & 5 & 10.79875 & 10.81343 & 9.90685 & 9.91755 & 1.09003 & 1.09037 & 1.54 \\
6.5 & 4 & 7.25067 & 7.26088 & 6.33883 & 6.34550 & 1.14385 & 1.14426 & 0.69 \\
7.0 & 4 & 4.80436 & 4.81169 & 4.06858 & 4.07300 & 1.18084 & 1.18136 & 0.28 \\
7.5 & 4 & 3.15320 & 3.15915 & 2.61438 & 2.61798 & 1.20610 & 1.20680 & 0.08 \\
8.0 & 5 & 2.05479 & 2.06146 & 1.67957 & 1.68369 & 1.22340 & 1.22437 & -0.01 \\
8.5 & 4 & 1.33201 & 1.33867 & 1.07812 & 1.08243 & 1.23549 & 1.23672 & -0.06 \\
9.0 & 4 & 0.86043 & 0.86561 & 0.69148 & 0.69485 & 1.24433 & 1.24575 & -0.08 \\
9.5 & 4 & 0.55467 & 0.55744 & 0.44326 & 0.44492 & 1.25134 & 1.25288 & -0.08 \\
10.0 & 5 & 0.35645 & 0.35752 & 0.28327 & 0.28404 & 1.25751 & 1.25923 & -0.07 \\
\bottomrule\end{tabular}
\end{table}

Table S6 collects the results for the 63 basis--distance pairs. The four bases are QZm, 5Zm, QZs and 5Z, with 5Zs in place of 5Z at 5.40 and 5.45 bohr. At 6, 8 and 10 bohr 5Zs is the fifth. QZ without midbond functions is not included. Extrema are taken separately for each column, and each ratio is formed within one basis. The last column gives the interaction-energy error in microhartree at the benchmark distances of Table~S2. We subtract the isolated-atom basis error $2E_{\rm H}+1$ from $\delta E$ using $2E_{\rm H}=-0.9999895692$ hartree in aug-cc-pV5Z. This uses isolated atoms in their own basis. It leaves basis superposition effects in the molecular interaction.

\paragraph{Sensitivity to the tail.}
We repeated the calculation at larger separations with aug-cc-pVQZ (QZ) and aug-cc-pV5Z (5Z) on the nuclei, and with midbond functions added to 5Z (5Zm). The main long-bond runs use $210\times200$ quadrature and $(d,l)=(31,7)$. Section S5 isolates the quadrature dependence of the 5Zm result at 20 bohr. The fixed-$1s$ Heitler--London (HL) control uses
$\Psi_{\rm HL}=(a_+a_-+a_-a_+)/\sqrt{2(1+S^2)}$ in tensor-product notation, with $a_\pm$ of Appendix A, $S=(1+R+R^2/3)e^{-R}$, $152\times150$ quadrature and $(25,6)$. Its Ritz gap at its own density is $\kappa_{\rm HL}$, and $r_{\rm HL}$ is the ratio of its own $T_c$ to $\kappa_{\rm HL}$.

\begin{table}[!ht]
\centering
\caption{Results from 10 to 20 bohr. Energies are in microhartree.}
\footnotesize
\setlength{\tabcolsep}{3pt}
\begin{tabular}{rlrrrrrrrr}\toprule
$R$&Basis&$T_c$&$\kappa_s^{\rm Ritz}$&$r$&$\kappa_s^{\rm Ritz}/\kappa_{\rm HL}$&$r_{\rm HL}$&$X$&$W_{10}$&$100(X/W_{10}-1)$\\\midrule
10 & QZ & 370.14 & 293.82 & 1.2598 & 1.0412 & 1.2308 & 7.6553 & 8.0716 & -5.16 \\
10 & 5Z & 357.18 & 284.04 & 1.2575 & 1.0066 & 1.2308 & 6.7646 & 8.0716 & -16.19 \\
10 & 5Zm & 356.73 & 283.41 & 1.2587 & 1.0043 & 1.2308 & 7.0883 & 8.0716 & -12.18 \\
12 & QZ & 59.964 & 46.299 & 1.2951 & 1.0043 & 1.2343 & 2.8440 & 2.5189 & +12.91 \\
12 & 5Z & 60.892 & 47.290 & 1.2876 & 1.0258 & 1.2343 & 2.5505 & 2.5189 & +1.25 \\
12 & 5Zm & 59.729 & 46.342 & 1.2889 & 1.0052 & 1.2343 & 2.5571 & 2.5189 & +1.52 \\
14 & QZ & 8.5164 & 6.1048 & 1.3950 & 0.83475 & 1.2344 & 0.98492 & 0.95879 & +2.73 \\
14 & 5Z & 10.064 & 7.3601 & 1.3674 & 1.0064 & 1.2344 & 0.98389 & 0.95879 & +2.62 \\
14 & 5Zm & 9.8909 & 7.2364 & 1.3668 & 0.98948 & 1.2344 & 0.96337 & 0.95879 & +0.48 \\
16 & QZ & 1.3206 & 0.72631 & 1.8182 & 0.64004 & 1.2342 & 0.42452 & 0.41932 & +1.24 \\
16 & 5Z & 1.6609 & 1.0066 & 1.6499 & 0.88705 & 1.2342 & 0.41900 & 0.41932 & -0.08 \\
16 & 5Zm & 1.7661 & 1.0907 & 1.6192 & 0.96119 & 1.2342 & 0.42045 & 0.41932 & +0.27 \\
18 & QZ & 0.33166 & 0.10144 & 3.2696 & 0.58583 & 1.2340 & 0.20651 & 0.20329 & +1.59 \\
18 & 5Z & 0.35230 & 0.12211 & 2.8851 & 0.70522 & 1.2340 & 0.20165 & 0.20329 & -0.80 \\
18 & 5Zm & 0.42092 & 0.16959 & 2.4820 & 0.97940 & 1.2340 & 0.21170 & 0.20329 & +4.14 \\
20 & QZ & 0.13230 & 0.020547 & 6.4391 & 0.78790 & 1.2339 & 0.10695 & 0.10673 & +0.21 \\
20 & 5Z & 0.12489 & 0.015262 & 8.1832 & 0.58526 & 1.2339 & 0.10606 & 0.10673 & -0.62 \\
20 & 5Zm & 0.14780 & 0.028965 & 5.1028 & 1.1107 & 1.2339 & 0.11207 & 0.10673 & +5.00 \\
\bottomrule\end{tabular}
\end{table}

In Table S7, $r=T_c/\kappa_s^{\rm Ritz}$, $X=T_c-(\pi^2/8)\kappa_s^{\rm Ritz}$, and the last column gives $100(X/W_{10}-1)$ before rounding. In atomic units $W_{10}=C_6/R^6+C_8/R^8+C_{10}/R^{10}$ with $C_6=6.4990267054059$, $C_8=124.39908358362$ and $C_{10}=3285.8284149674$ \cite{MB}. 

\noindent For a hydrogenic $1s$ orbital the probability of the wrong half-space is $(1+R/2)e^{-R}/2$ by radial integration. For the symmetric HL pair the same-side probability is therefore asymptotic to $(1+R/2)e^{-R}$, since the exchange contribution is $O(S^2)$. The molecular $D$ divided by this leading expression is about 1.08, 1.04 and 1.02 at 8, 9 and 10 bohr. The localization bound in Appendix A is coarser.

\paragraph{Why the long-range gap depends on the basis.}
The ratio $\ks^{\rm Ritz}/\kappa_{\rm HL}$ in Table S7 changes irregularly with distance and basis. The cause is the tail of the Gaussian orbitals. A nearly constant multiplier on each atom changes sign where the density between the atoms is lowest, so the gap depends on the density near the midplane, at a distance of about $R/2$ from both nuclei. We tested this with the stored amplitudes, on the grid and in the trial space of the HL control. With the FCI density for $|z|<R/4$ and the HL density elsewhere, joined smoothly over about 1 bohr, $\ks^{\rm Ritz}/\kappa_{\rm HL}$ keeps its value to within $2\times10^{-4}$ in all 18 cases of Table S7. With the two regions interchanged it equals one to the same accuracy.

The error near the midplane is that of the atomic orbital. We took the leading $1s$ orbital $\varphi$ of one atom from the stored QZ and 5Z amplitudes at 20 bohr. Between 0.5 and 4 bohr from the nucleus $\varphi^2$ follows the exact $e^{-2r}/\pi$ to within $1.1\%$ in QZ and $0.2\%$ in 5Z. At 8, 9 and 10 bohr it is 0.61, 0.51 and 0.67 times the exact value in QZ, and 0.91, 0.69 and 0.54 times in 5Z. The density formed from $\varphi^2$ on the two atoms, without any interaction between them, reproduces $\ks^{\rm Ritz}/\kappa_{\rm HL}$ to within $0.008$ at every distance in both bases. The midbond functions repair the tail up to 18 bohr, where the ratio stays between 0.96 and 1.01. At 20 bohr they overshoot. The midplane density is then $8\%$ above the HL density on the axis and $76\%$ above it at 4 bohr from the axis, and the gap is $11\%$ larger. In 5Zm the conditional orbital of one electron with the other at a nucleus, together with its mirror image, gives the ratio to within $0.003$.

These errors affect the gap much more than $X$. At 20 bohr the largest and smallest gaps differ by a factor of 1.9, and the values of $X$ by $6\%$. If we keep $X$ and replace the gap by $\kappa_{\rm HL}$, whose density has the exact atomic tail, the ratio $\pi^2/8+X/\kappa_{\rm HL}$ is 5.34 in QZ, 5.30 in 5Z and 5.53 in 5Zm, compared with 6.44, 8.18 and 5.10 for $\tc/\ks^{\rm Ritz}$. This is an estimate and not a complete-basis limit, because the interaction also changes the density between the atoms. At 5.45 bohr the midplane is only 2.7 bohr from the nuclei, where the orbital tails are accurate. There the density formed from $\varphi^2$ gives the same gap as the one formed from $e^{-2r}/\pi$ to within $0.02\%$ in both bases, far below the margin of $0.4\%$ by which $\tc/\ks^{\rm Ritz}$ exceeds one.

\paragraph{What the subtraction tests.}
The fixed-density adiabatic connection \cite{Strom} writes the correlation part of the functional at interaction strength $\tau$ as
\[
 E_c^{\tau}=F^{\tau}[n]-T_s[n]-\tau E_{\rm Hx}[n],\qquad
 T_c^{\tau}=E_c^{\tau}-\tau\,\partial_{\tau} E_c^{\tau} .
\]
The second identity follows wherever the derivative is given by the interaction expectation. A contribution $-\tau^2 A$ would therefore give $+\tau^2 A$ in $T_c^{\tau}$. A related variational analysis with fixed monomer densities balances a quadratic kinetic cost against a linear interfragment coupling \cite{Kooi}. Neither argument establishes quadratic dependence up to $\tau=1$ for the dissociating molecule. The subtraction of $(\pi^2/8)\kappa_s^{\rm Ritz}$, the bound in Eq.~(1) of the Letter at $D\to0$ with the Ritz value in place of the gap, thus compares energy scales without isolating a dispersion channel. With midbond functions $X$ exceeds $W_{10}$ by $1.52\%$, $0.48\%$ and $0.27\%$ at 12, 14 and 16 bohr. At 18 and 20 bohr the deviations grow to $+4.14\%$ and $+5.00\%$, and they become $-0.80\%$ and $-0.62\%$ when the midbond functions are removed. The agreement in scale survives these basis changes, whereas the sign of $X-W_{10}$ does not.

\subsection*{Sensitivity to the reference energy and midbond functions}

\paragraph{A distance-dependent reference.}
Replacing $\pi^2/8$ in $X$ by the Heitler--London ratio $r_{\rm HL}(R)$ gives
$X_{\rm HL}=T_c-r_{\rm HL}(R)\kappa_s^{\rm Ritz}$, with both energies taken from the interacting molecule. At 10 bohr this changes the deviation from $-12.18\%$ to $-2.12\%$. At 18 and 20 bohr it hardly affects the excess. For a fractional change $\xi$ in the original coefficient the relative change of $X$ is $-\xi(\pi^2/8)\kappa_s^{\rm Ritz}/X$. In 5Zm a change of $1\%$ in the coefficient changes $X$ by $22\%$ at 12 bohr and by $3.2\%$ at 16 bohr. This explains the sensitivity at shorter distances even when the two reference ratios are close.

\paragraph{Interaction energy.}
As a separate test of the basis we used the counterpoise prescription of Boys and Bernardi \cite{BB}. From the clamped-nuclei energy, including $1/R$, we subtract twice the energy of an isolated atom computed in the full dimer basis at the same geometry. The other proton has zero charge in this atomic calculation and the midbond functions, when present, are retained. In Table S8 the Own column uses the 5Zm dimer and two isolated atoms, each in its own aug-cc-pV5Z basis. Energies are in microhartree. The benchmark is $10^6(E_{\rm BO}+1)$ with $E_{\rm BO}$ in hartree from Table IV of arXiv:1007.0322 \cite{pach}. The last column uses 5Zm.

\begin{table}[!ht]
\centering
\caption{Interaction energies in microhartree, and the deviation of $X_{\rm HL}$ from $W_{10}$.}
\setlength{\tabcolsep}{5pt}
\begin{tabular}{r r rrr r r}\toprule
 & & \multicolumn{3}{c}{Counterpoise} & Own & $100(X_{\rm HL}/W_{10}-1)$\\
\cmidrule(lr){3-5}
 $R$ (bohr) & Benchmark & QZ & 5Z & 5Zm & 5Zm & (\%)\\\midrule
10 & -8.75575 & -8.22931 & -8.38177 & -8.71144 & -8.82867 & -2.12 \\
12 & -2.54597 & -2.43314 & -2.46505 & -2.52474 & -2.62136 & +0.47 \\
14 & -0.96068 & -0.93114 & -0.93909 & -0.95086 & -1.02160 & -0.06 \\
16 & -0.41959 & -0.41026 & -0.41258 & -0.41518 & -0.47360 & +0.15 \\
18 & -0.20334 & -0.19991 & -0.20067 & -0.20129 & -0.24920 & +4.11 \\
20 & -0.10674 & -0.10533 & -0.10558 & -0.10575 & -0.13414 & +5.00 \\
\bottomrule\end{tabular}
\end{table}

With counterpoise the 5Zm interaction energy recovers about $99\%$ of the benchmark magnitude from 12 to 20 bohr. This test concerns a total energy difference. It supplies no counterpoise correction to $T_c$ or the gap.

\paragraph{Sensitivity to the midbond functions.}
We kept aug-cc-pV5Z on the nuclei. At the midpoint each of the $s,p,d$ channels carried either no functions, the two tight exponents $0.72,2.16$, the shifted set $0.12,0.36,1.08,3.24$, or the full 5Zm set of Sec.~S3. Each change requires a new correlated wave function. For the two additional bases, increasing the prolate quadrature from $210\times200$ to $300\times280$ at fixed $(31,7)$ changed the deviations in Table S9 by less than $0.001$ percentage points.

\begin{table}[!ht]
\centering
\caption{Deviation of $X$ from $W_{10}$ and recovered interaction energy for four midbond sets.}
\begin{tabular}{lrrrr}\toprule
&\multicolumn{2}{c}{$100(X/W_{10}-1)$}&\multicolumn{2}{c}{Interaction recovered (\%)}\\
\cmidrule(lr){2-3}\cmidrule(lr){4-5}
Midbond & 18 bohr & 20 bohr & 18 bohr & 20 bohr\\\midrule
None & -0.80 & -0.62 & 98.69 & 98.92 \\
Tight & -0.69 & -0.61 & 98.69 & 98.92 \\
Shifted & +2.75 & +3.09 & 98.90 & 99.01 \\
Full & +4.14 & +5.00 & 98.99 & 99.07 \\
\bottomrule\end{tabular}
\end{table}

Removing only the exponents $0.08$ and $0.24$ from each midbond channel reverses the sign of the deviation at both distances, while the fraction of interaction energy recovered changes by less than half a percentage point. Thus the positive excess over $W_{10}$ in 5Zm is sensitive to the description of the bond. Closeness to $W_{10}$ alone cannot rank these bases for $T_c$.

\section*{S8. Spectral estimates}
\paragraph{Discreteness.}
Use the notation of Appendixes A and B. At $R\ge256$ the two trial functions $1,f_0$ have a span with quotient below $1/8$.
We next exclude a low continuum threshold. Taking the norm over $y$ contracts the $x$ derivative, while $h_y\ge e$ and $W\ge0$. For real $f$ one may replace $gf$ by $g|f|$ in the one-electron energy. Thus Eq.~(B1) of the Letter yields
\begin{equation}
 q_h[gf]\le\E(f)+(E-e)\|gf\|^2 .
\end{equation}
Impose the two linear constraints $\langle a_\pm,\chi_\pm gf\rangle=0$. Each near piece now has isolated hydrogen energy per squared norm at least $-1/8$, the next atomic level. Repeating the localization argument with the same far bound gives $q_h[gf]\ge(-1/4-4/R)\|gf\|^2$. As $e\le-1/2$, by testing $h$ with $a_+$, and $E-2e\le16/R$, we obtain
\begin{equation}
 \E(f)\ge(1/4-20/R)\|gf\|^2 .
\end{equation}
For $R\ge256$ the coefficient exceeds $1/8$. The subspace below $1/8$ consequently has dimension at most two. Constants and $f_0$ span a two-dimensional space with quotient strictly below $1/8$, by oddness and the upper bound. The min--max principle gives exactly two discrete spatial levels there.

\paragraph{Exchange-resolved test at 7 bohr.}
For each basis we diagonalized the spatially symmetric and antisymmetric pair matrices in all eight $D_{2h}$ sectors. For $\Delta_S$ we discarded the symmetric ground level, then minimized over the remaining levels. For $\Delta_T$ we took the lowest spatially antisymmetric level relative to the ground state. For a normalized symmetric coefficient matrix $\mathbf C$ in real orthonormal orbitals and $M_{ij}=\langle i|f|j\rangle$, the numerator of $c_f$ is $\operatorname{tr}(\mathbf CM\mathbf CM)$. We used the odd axial Ritz multiplier of Sec.~S3 and, separately, $\tanh z$. Integrating over the positive half and reflecting by parity gives $M$. We used 160 radial nodes, 80 angular nodes on the half interval, and $2l_{\max}+1$ azimuths with $l_{\max}$ the largest orbital angular momentum. The smaller grid used 108 and 58 nodes. The number variance follows from $D=(1+\langle\operatorname{sgn}(z_x)\operatorname{sgn}(z_y)\rangle)/2$.

\begin{table}[!ht]
\centering
\caption{Exchange-resolved estimate at 7 bohr. Energies are in millihartree.}
\small
\begin{tabular}{llrrrrrr}\toprule
Basis & $f$ & $w_+$ & $w_+\Delta_S$ & $w_-\Delta_T$ & Sum & $Q_f$ & $T_c/\beta(D)$\\\midrule
5Zm & Ritz & 0.0042265 & 1.36618 & 0.19278 & 1.55897 & 4.07300 & 4.68797 \\
5Zm & $\tanh z$ & 0.0041426 & 1.33909 & 0.19280 & 1.53189 & 4.18413 & 4.68797 \\
QZ & Ritz & 0.0042261 & 1.36976 & 0.19069 & 1.56046 & 4.05977 & 4.66844 \\
QZ & $\tanh z$ & 0.0041437 & 1.34306 & 0.19071 & 1.53377 & 4.17778 & 4.66844 \\
\bottomrule\end{tabular}
\end{table}

The weights in Table S10 are $w_\pm=(1\pm c_f)/2$. In 5Zm, $\Delta_S=323.245$ and $\Delta_T=0.19360$ millihartree. For the Ritz multiplier the symmetric sector carries only $0.42\%$ of the squared norm but contributes $1.37$ of the $1.56$ millihartree in the sector sum, compared with $Q_f=4.07$ millihartree. The spectral estimate, Eq.~(B2) of the Letter, bounds $Q_f$ from below for a given multiplier. Its right side need not be a lower bound on the gap, which is an infimum over multipliers. The lower bound on the gap itself is $\min(\Delta_S,\Delta_T)$ (Appendix B of the Letter), here $\Delta_T$. Equation~(1) of the Letter limits the gap from above to $T_c/\beta(D)$. We report these spectral values as a diagnostic because the spectral argument uses an eigenfunction of the full Hamiltonian and multiplication by $f$ can take the FCI state outside its orbital space.

\section*{S9. Constants in the lower bound on $T_c$}
Appendix C of the Letter uses a lower bound on the hydrogen ground state $\Psi>0$ in fixed boxes near opposite nuclei. This section writes out the three steps and shows that their constants do not depend on $R$. We use the coordinates $s=x-\mathbf R_-$ and $t=y-\mathbf R_+$ of Appendix C and take $R\ge64$.

\paragraph{Kinetic energy.}
By exchange symmetry $T=\|\nabla_x\Psi\|^2=\|\nabla_y\Psi\|^2$. The Cauchy--Schwarz and Hardy inequalities bound each of the four attraction terms,
\[
 \Bigl\langle\frac1{|x-\mathbf R_\pm|}\Bigr\rangle
 \le\Bigl\|\frac{\Psi}{|x-\mathbf R_\pm|}\Bigr\|
 \le2\|\nabla_x\Psi\|=2\sqrt T ,
\]
and likewise for $y$. Since $E<0$ and $W\ge0$, the energy equation gives $T\le8\sqrt T$, so $T\le64$.

\paragraph{Mass near opposite nuclei.}
Appendix C gives $\int e^{2\lambda d}p\le C_\lambda$ with $d$ the distance to the nearer nucleus. Hence a radius $\varrho$ independent of $R$ exists for which both electrons lie within $\varrho$ of a nucleus with probability at least $7/8$. Take $R\ge2\varrho+3$, so that the two balls are on opposite sides of the midplane. Both electrons are in the same ball with probability at most $D$. The two arrangements with electrons in opposite balls have equal probability by exchange symmetry. For $R$ so large that $D\le1/8$, the arrangement $|s|<\varrho$, $|t|<\varrho$ therefore has probability at least $(7/8-1/8)/2=3/8$. Hardy's inequality also gives
\[
 \int_{|s|<\epsilon}\Psi^2\le\epsilon^2\Bigl\|\frac{\Psi}{|s|}\Bigr\|^2\le4\epsilon^2T\le256\,\epsilon^2 ,
\]
and the same for $t$. For $\epsilon\le1/64$ the two small balls remove at most $1/8$. The set
\[
 K=\{\epsilon\le|s|\le\varrho,\ \epsilon\le|t|\le\varrho\}
\]
thus carries probability at least $1/4$, and $\sup_K\Psi^2\ge1/(4|K|)$.

\paragraph{Pointwise lower bound.}
On the larger set $K'=\{\epsilon/2<|s|<\varrho+1,\ \epsilon/2<|t|<\varrho+1\}$ each electron is at least $\epsilon/2$ from its own nucleus. Its distance to the other nucleus is at least $R-\varrho-1$, and the distance between the electrons is at least $R-2\varrho-2$. Both are at least one. The potential on $K'$ is therefore bounded in magnitude by $4/\epsilon+3$, and Appendix A gives $|E|\le9/8$. In the coordinates $(s,t)$ the sets $K$ and $K'$ do not depend on $R$, and $K'$ is connected as a product of two spherical shells. The Harnack inequality for positive solutions of the Schr\"odinger equation \cite{as} gives $\sup_K\Psi\le C_H\inf_K\Psi$, where $C_H$ depends only on $K$, $K'$ and the bound on the potential and energy. Hence
\[
 \Psi\ge c_0=\frac1{2C_H\sqrt{|K|}}\quad\text{on }K .
\]
Choose the boxes of Appendix C with $\Omega_s\times\Omega_t\subset K$. Then $g\ge c_0|\Omega_t|^{1/2}$ on $\Omega_s$. Since $\|g\|_2=1$, the Cauchy--Schwarz inequality gives $\int_{\Omega_s}g^{-1}\ge|\Omega_s|^{3/2}$, and $b\ge c_0|\Omega_s|^{1/2}$ on $\Omega_t$. These are the constants $c_1$ and $c_2$ of Appendix C.

\endgroup